%% file: main.tex
\documentclass[reprint,amsmath,amssymb,aps,prl,superscriptaddress, showpacs, eprint]{revtex4-2}
\input{preamble}

\newcommand{\romegap}{\Omega_p}
\newcommand{\rxel}{l}

\newcommand{\wfp}{\phi\ph}

\newif\ifcompressionnotes
\compressionnotestrue

\begin{abstract}
    We study many-body quantum geometry of cavity quantum materials. 
    We show that an off-resonant cavity imprints its photon quantum geometry onto the many-body ground state when the photon energy is much larger than the characteristic electronic energies. 
    This {\it quantum geometric imprinting} persist even for a single-mode cavity coupled to a macroscopically large number of electrons, while leaving all single-particle equilibrium properties unaffected in this limit.
    We further discuss the effects of quantum geometric imprinting on optical responses. 
    Our results establish optical cavities as a means of directly controlling the many-body quantum geometry of materials.
\end{abstract}

\begin{document}

\title{
    Imprinting quantum geometry from cavity photons onto matter
}
\date{\today}
\author{Yugo Onishi}
\affiliation{Department of Physics, Stanford University, Stanford, CA 94305, USA}
\author{Trithep Devakul}
\affiliation{Department of Physics, Stanford University, Stanford, CA 94305, USA}

\maketitle

\textit{Introduction. ---}
Ground states of quantum matter exhibit rich structures beyond classical systems. Recent studies have revealed the importance of a ground-state property called quantum geometry.
It is characterized by the quantum geometric tensor, consisting of two quantities: the Berry curvature~\cite{Xiao2010}, encoding the topological information, and the quantum metric~\cite{marzari1997}, encoding the quantum fluctuations. 
The quantum geometric tensor of single-particle Bloch states plays a crucial role in the realization of exotic quantum phases, such as superconductivity~\cite{peotta2015} and fractional Chern insulators~\cite{claassen2015,wang2021a,ledwith2022,tan2024}. 

Many-body quantum states can also be characterized by their quantum geometry~\cite{niu1985,souza2000}. 
This many-body quantum geometry is directly related to various observables, including (fractional) quantum Hall conductance~\cite{niu1985}, optical responses~\cite{souza2000}, and density fluctuations~\cite{onishi2025b,tam2024c,balut2025a}. The relation to optical responses further leads to nontrivial relations between the ground state properties and excitations, such as the topological bound on the energy gap~\cite{onishi2024e,batra_bound_2024}. 

Because quantum geometry governs so many material properties, controlling it directly would offer a powerful route to engineering quantum matter.
In practice, however, the quantum geometry of a material is fixed by its microscopic details.  
Experimental tuning knobs such as gate voltage can modify the quantum geometry, but they typically do so by modifying the electronic structure as a whole, so that changes in the geometry are accompanied by changes in other properties. 
A more direct means of controlling quantum geometry has thus remained elusive.

Recent advances in cavity quantum electrodynamics offer a unique opportunity for controlling quantum matter~\cite{forn-diaz2019,hubener2021}, forming the field of cavity quantum materials. 
Even in equilibrium without driving, the quantum fluctuations of electromagnetic fields in a cavity can affect material properties, and they are actively being investigated both experimentally~\cite{scalariUltrastrongCouplingCyclotron2012,smolkaCavityQuantumElectrodynamics2014,paravicini-baglianiMagnetotransportControlledLandau2019,thomasLargeEnhancementFerromagnetism2021,appugliese2022,jarcCavitymediatedThermalControl2023,thomasExploringSuperconductivityStrong2025,enkner2025,kerenCavityalteredSuperconductivity2026,mehioCavityengineeredFerroelectricitySrTiO$_3$2026} and theoretically~\cite{chirolliDrudeWeightCyclotron2012,sentefCavityQuantumelectrodynamicalPolaritonically2018,schlawinCavityMediatedElectronPhotonSuperconductivity2019,ashidaQuantumElectrodynamicControl2020,ashida2021,latiniFerroelectricPhotoGround2021,rokajFreeElectronGas2022,eckhardt2022,rokajWeakenedTopologicalProtection2023,roman-rocheLinearResponseTheory2025,rioloTuningFermiLiquids2025,kulkarniChiralVacuumEngineering2026,dag2026}.  

In this work, we study the ground-state quantum geometry of cavity quantum materials, and show that an optical cavity can provide direct control of the quantum geometric tensor. 
We consider a uniform single-mode cavity whose frequency is much higher than any excitations of the material. 
In this setting, the optical cavity hosts a quantum photon with a nontrivial quantum geometry, tunable via photon number and cavity geometry. 
We show that this geometry directly contributes to the many-body quantum geometric tensor of the cavity quantum material, via an process we call `quantum geometric imprinting'.

Importantly, it is the \textit{many-body} quantum geometry that the photon's quantum geometry is imprinted onto.  
This effect survives even in the thermodynamic limit $N\to \infty$ with a single-mode cavity and $N$ electrons (we will define this limit more precisely later). 
At the same time, the average energy density, and hence all local expectation values, are unaffected up to corrections of order $\mathcal{O}(1/N)$.
The cavity therefore acts selectively on the many-body quantum geometry, which arises from non-local collective correlations of the many-electron state. 
Finally, we show that quantum geometric imprinting leads to direct signatures in the optical conductivity, allowing it to be quantified experimentally.

\textit{Model. ---}
We consider $N$ electrons in two dimensions coupled to a single, spatially uniform cavity mode. The Hamiltonian is
\begin{align}
    H &= H_e + \hbar\omega_p\qty(\cre{a}\ani{a}+\frac{1}{2})
    -\frac{q}{M}\vec{P}\vdot\vec{A}
    +\frac{q^2}{2M}\vec{A}^{\,2}, \label{eq:Htot_1}\\
    H_e &= \sum_{i=1}^N\qty[\frac{\vec{p}_i^2}{2m}+V(\vec{r}_i)]
    +\sum_{i<j}U(\vec{r}_i-\vec{r}_j). \label{eq:He_mb}
\end{align}
Here, $\vec{r}_i$ and $\vec{p}_i$ are the position and momentum of the $i$th electron, $m$ and $e(<0)$ are its mass and charge, $V$ is a periodic potential, and $U$ is a two-body interaction. $\ani{a}$ is the photon annihilation operator that satisfies $\comm{\ani{a}}{\cre{a}}=1$, and $\omega_p$ is the (bare) photon frequency. The electrons couple to the photon only through the center-of-mass momentum $\vec{P}=\sum_i\vec{p}_i$, whose mass and charge are $M=Nm$ and $q=Ne$, respectively. $\vec{A}$ is the uniform vector potential of the cavity field, and is related to $\ani{a}$ as
\begin{align}
    \vec{A} &= A_0\qty(\vec{e}\ani{a}+\vec{e}^{\,*}\cre{a}),
    \qquad \vec{e}=(\cos\theta,i\sin\theta). \label{eq:A-a}
\end{align}
Here, $A_0=\sqrt{\hbar/(2\epsilon V_c\omega_p)}$ is the zero-point fluctuation of the field, set by the cavity mode volume $V_c$ and permittivity $\epsilon$. $\vec{e}$ is the polarization vector of the field: it is linear for $\theta=0$ and circular for $\theta=\pm\pi/4$. 

For later convenience, we also introduce the dimensionless collective coupling
\begin{align}
    \cpl &\equiv \sqrt{\frac{q^2A_0^2}{M\hbar\omega_p}}
    =\sqrt{\frac{Ne^2A_0^2}{m\hbar\omega_p}}. \label{eq:collective_coupling}
\end{align}

\begin{figure}
    \centering
    \includegraphics{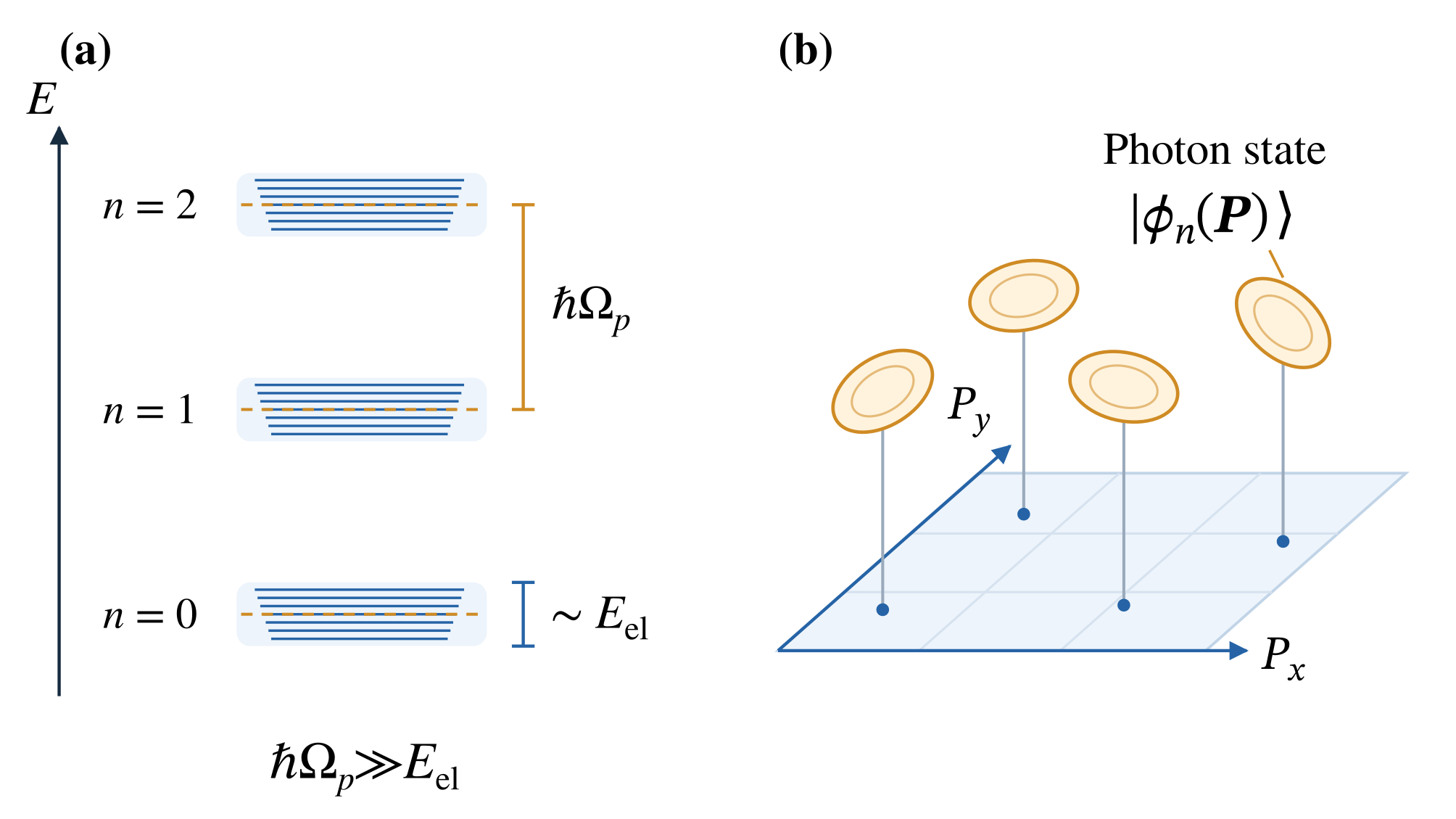}
    \caption{Imprinting photon quantum geometry onto electrons. (a) The photon energy $\hbar\romegap$ is assumed to be much larger than the electronic energy scale $E_{\rm el}$. (b) The photon state $\ket{\wfp_n(\vec{P})}$ depends on the electronic center-of-mass momentum $\vec{P}$.}
    \label{fig:schematics}
\end{figure}

\textit{Effective Hamiltonian. ---}
We focus on the regime where the effective photon energy $\hbar\romegap$ (defined below) is much larger than the electronic energy scale $E_{\rm el}$ (Fig.~\ref{fig:schematics}(a)). The photons then adiabatically follow the electronic center-of-mass momentum $\vec{P}$ with a $\vec{P}$-dependent photon state. 
This can be seen by rewriting the Hamiltonian~\eqref{eq:Htot_1} as 
\begin{align}
    H &= H_e + \hbar\romegap\qty(\cre{b}(\vec{P})\ani{b}(\vec{P}) + \frac{1}{2}) + \sum_{\alpha\in\{x,y\}} \frac{P_{\alpha}^2}{2\tilde{M}_\alpha} - \frac{\vec{P}^2}{2M} \label{eq:Htot_2}
\end{align}
Here, $\tilde{M}_{\alpha} = (1 + 2\cpl^2 |e_{\alpha}|^2) M$ is the renormalized mass for the center-of-mass motion, $\romegap = \omega_p \sqrt{\tilde{M}_x\tilde{M}_y}/M$ is the effective photon frequency, $\ani{b} = \ani{a}\cosh r + \cre{a}\sinh r$ is the photon operator after the Bogoliubov transformation with a squeezing parameter $r= (1/4)\log[\tilde{M}_x/\tilde{M}_y]$, and $\hat{b}(\vec{P}) = \hat{b} - (\cpl/\hbar)(\rxel_x P_x \cos\theta + i \rxel_y P_y \sin\theta)$. $\rxel_{\alpha}= \sqrt{\hbar/(\tilde{M}_{\alpha}\romegap)}$ is the length scale associated with the center-of-mass motion. 
When $\hbar\romegap\gg E_{\rm el}$, the photon state follows the Fock state $\ket{\wfp_n(\vec{P})}$, corresponding to the $\vec{P}$-dependent mode $\ani{b}(\vec{P})$ (Fig.~\ref{fig:schematics}(b)). 

Formally, we can find the effective Hamiltonian~\cite{ashida2021,SM} by applying a unitary $U_p(\vec{P})$ that maps $\ket{\wfp_n(\vec{P})}$ to $\ket{\wfp_n(\vec{0})}$ and projecting it onto $n=0$ sector as:
\begin{align}
    &H_{\rm eff} = \sum_{i}\frac{(\vec{p}_i-\vec{P}/N)^2}{2m}+\sum_{\alpha}\frac{P_\alpha^2}{2\tilde{M}_\alpha} \nonumber\\
    &\qquad +\sum_{i}V_{\rm eff}(\vec{r}_i,\vec{P})+\sum_{i<j}U(\vec{r}_i-\vec{r}_j), \label{eq:Heff_mb}\\
    &V_{\rm eff}(\vec{r}_i,\vec{P})
    =\sum_{\vec{G}} V_{\vec{G}}
    e^{-\vec{G}^{T}g_0^{(p)}\vec{G}/2}
    e^{i\vec{G}\vdot[\vec{r}_i+\vec{A}_0^{(p)}(\vec{P})]},
    \label{eq:Veff_mb}
\end{align}
where $V(\vec{r})=\sum_{\vec{G}}V_{\vec{G}}e^{i\vec{G}\vdot\vec{r}}$.

The cavity effects enter $H_{\rm eff}$ in two ways. First, the center-of-mass mass is renormalized to $\tilde{M}_{\alpha}$. Second, the periodic potential is dressed by the quantum geometry of the photon state $\ket{\wfp_0(\vec{P})}$: its Berry connection $\vec{A}_0^{(p)}(\vec{P})\equiv \mel{\wfp_0(\vec{P})}{i\hbar\nabla_{\vec{P}}}{\wfp_0(\vec{P})}$ and its quantum geometric tensor 
$Q\ph_{0,\alpha\beta}\equiv \hbar^2\mel{\partial_{P_\alpha}\wfp_0}{\qty(1-\ketbra{\wfp_0}{\wfp_0})}{\partial_{P_\beta}\wfp_0}$, whose real and imaginary parts give the photon quantum metric and Berry curvature,
\begin{align}
    &g_0^{(p)} \equiv \Re Q\ph_{0,xy} = \cpl^2
    \begin{pmatrix}
        \rxel_x^2\cos^2\theta & 0\\
        0 & \rxel_y^2\sin^2\theta
    \end{pmatrix}, \label{eq:photon_metric_general}\\
    &\Omega_0^{(p)} \equiv -2\Im Q\ph_{0,xy}= -\cpl^2\rxel_x\rxel_y\sin(2\theta).
    \label{eq:photon_curvature_general}
\end{align}

The intuition behind Eq.~\eqref{eq:Veff_mb} is simple. The potential $V_{\vec{G}}e^{i\vec{G}\vdot\vec{r}_i}$ kicks the center-of-mass momentum from $\vec{P}$ to $\vec{P}+\hbar\vec{G}$, so the photons must follow from $\ket{\wfp_0(\vec{P})}$ to $\ket{\wfp_0(\vec{P}+\hbar\vec{G})}$. The overlap of the two photon states, $\braket{\wfp_0(\vec{P})}{\wfp_0(\vec{P}+\hbar\vec{G})}\simeq e^{-\vec{G}^{T}g_0^{(p)}\vec{G}/2}e^{i\vec{G}\vdot\vec{A}\ph_0}$, multiplies $V_{\vec{G}}$: the photon quantum metric suppresses $V_{\vec{G}}$ at large $\vec{G}$, while the Berry connection adds momentum-dependent phases. The interaction $U$ is unchanged since it does not change $\vec{P}$. Eq.~\eqref{eq:Heff_mb} is valid for $\cpl V_G \tilde{E}_G^{1/2}/(\hbar\romegap)^{3/2} \ll 1$ with $\tilde{E}_G=\hbar^2G^2/(2\tilde{M})$ (see SM~\cite{SM} for this condition and the extension to the $n$-photon case).

\textit{Many-body quantum geometry. ---} 
The ground-state quantum geometry of the full system also involves the photon states.
The many-body quantum geometric tensor is defined with the twisted boundary condition~\cite{niu1985}: translating any electron by the system length $L_\alpha$ along the $\alpha=x,y$ direction multiplies the wavefunction by a phase factor $e^{i\kappa_\alpha L_\alpha}$. For $N$ electrons, this twist shifts the center-of-mass momentum by $N\hbar\vec{\kappa}$.
For the twisted state, we define the periodic state $\ket{\Phi(\vec{\kappa})}=e^{-iN\vec{\kappa}\vdot\vec{R}}\ket{\Psi_{\vec{\kappa}}}$ with the center-of-mass position $\vec{R}=\sum_i\vec{r}_i/N$. Then the many-body quantum geometric tensor is defined as
\begin{align}
    Q_{\alpha\beta}(\vec{\kappa})
    &\equiv\mel{\partial_{\kappa_\alpha}\Phi}
    {(1-\ketbra{\Phi}{\Phi})}{\partial_{\kappa_\beta}\Phi}. \label{eq:QG_free}
\end{align}
The tensor $Q$ has units of squared length and is extensive in the number of electrons, as we will see. Its real and imaginary parts give the many-body quantum metric $g_{\alpha\beta}=\Re Q_{\alpha\beta}$ and the Berry curvature $\Omega=-2\Im Q_{xy}$, respectively.

The ground state of the whole system $\ket{\Phi(\vec{\kappa})}$ can be written in terms of the ground state of the effective Hamiltonian as
\begin{align}
    \ket{\Phi(\vec{\kappa})}
    &=U_p(\vec{P}+N\hbar\vec{\kappa})
    \ket{\Phi_e(\vec{\kappa})}\ket{\wfp_0(\vec{0})}. \label{eq:Psi_U_mb}
\end{align}
Here, $\ket{\Phi_e(\vec{\kappa})}$ is the periodic state corresponding to the ground state of the effective Hamiltonian~\eqref{eq:Heff_mb} with twist $\vec{\kappa}$, and $U_p(\vec{P})$ maps the reference vacuum $\ket{\wfp_0(\vec{0})}$ to $\ket{\wfp_0(\vec{P})}$ (note that $\bm{P}$ here is an operator acting on $\ket{\Phi_e(\vec{\kappa})}$, so $U_p$ entangles the photon with the electrons). 
Then we can rewrite the many-body quantum geometric tensor for $\ket{\Phi(\vec{\kappa})}$ as
\begin{align}
    Q_{\alpha\beta}
    &=Q^{(ep)}_{\alpha\beta}+N^2Q^{(p)}_{0,\alpha\beta},
    \label{eq:mbQ}\\
    Q^{(ep)}_{\alpha\beta}
    &\equiv\mel{D_{\kappa_\alpha}\Phi_e}
    {(1-\ketbra{\Phi_e}{\Phi_e})}{D_{\kappa_\beta}\Phi_e}. \label{eq:Qcov_mb}
\end{align}
Here, $D_{\kappa_\alpha}\equiv\partial_{\kappa_\alpha} -iN A_{0,\alpha}^{(p)}(\vec{P}+N\hbar\vec{\kappa})$ is the covariant derivative with the photon's Berry connection $\vec{A}\ph_0$. The many-body quantum geometry of the full system $\ket{\Phi}$ is generally not the same as that of the effective Hamiltonian $\ket{\Phi_e}$, which misses the photon contribution $N^2Q\ph$ entirely. 
We note that for a unique ground state gapped for arbitrary twist, the full and effective Hamiltonians have the same ground-state Chern number, as shown in SM~\cite{SM}.

Eq.~\eqref{eq:mbQ} is the main result of this work. It shows that the photon quantum geometry $Q\ph$ is imprinted onto the many-body quantum geometry of the electrons, which we call \textit{quantum geometric imprinting}. For the rest of this work, we will explore the consequences of the quantum geometric imprinting in several examples, including single electron ($N=1$) and those in the thermodynamic limit ($N\to\infty$).

\textit{Example: free electron gas. ---}
The imprinting is most transparent for a free electron gas with $V=U=0$. In this case, $H_{\rm eff}$ reduces to the kinetic terms in Eq.~\eqref{eq:Heff_mb} without approximation, and the eigenstates of the full system are $\ket{\chi_{\rm rel}}\ket{\vec{P}}\ket{\wfp_n(\vec{P})}$, where $\ket{\chi_{\rm rel}}$ is an eigenstate of the relative kinetic energy independent of $\vec{P}$, and $\ket{\vec{P}}$ is the center-of-mass plane wave. The electronic part $\ket{\chi_{\rm rel}}\ket{\vec{P}}$ is geometrically trivial, so that the quantum geometric tensor for fixed $\chi_{\rm rel}$ and $n=0$ is given by
\begin{align}
    Q^{\rm free}_{\alpha\beta} &=N^2Q^{(p)}_{0,\alpha\beta}.
    \label{eq:mbQ_free}
\end{align}
Thus, even though the electrons' states are trivial plane waves, the system acquires nontrivial many-body quantum geometry entirely through the $\vec{P}$-dependent photon dressing. Note that since the free electron gas is gapless, $Q^{\rm free}$ is defined only formally by fixing the internal relative motion $\ket{\chi_{\rm rel}}$~\cite{souza2000}; nevertheless, it illustrates the mechanism underlying the gapped cases discussed below.

\textit{Single electron. ---} At $N=1$, the electron feels an effective mass and an effective potential~\eqref{eq:Veff_mb} due to the quantum geometric imprinting. A special case of Eq.~\eqref{eq:Heff_mb} for a single electron was previously derived in the literature~\cite{masuki2023,ashida2021}. The cavity photon controls the band structure through the effective mass and the photon quantum metric. The shape of the effective potential can also be tuned through the photon number $n$. 
A particularly interesting case occurs when the cavity photon is circularly polarized.
In this case, the photon's uniform Berry curvature is directly imprinted onto the electron.
This chiral cavity therefore provides a direct realization of the ``infinite Chern band'' model in a periodic potential~\cite{tan2024,guoMathematicalStudyPeriodic2026,guoSemiclassicalBandSplitting2026}.
This model can realize Chern bands with arbitrarily high Chern number, even for a simple square lattice potential~\cite{tan2024}.
An extended discussion of the single-electron case is provided in SM~\cite{SM}. 

\textit{Thermodynamic limit. ---}
\label{sec:thermodynamic_limit}
We now turn to $N$ electrons and consider the thermodynamic limit. We define the thermodynamic limit as $N\to\infty$, the cavity volume $V_c\to\infty$, with $N/V_c$, the electron density, the bare cavity frequency, and the polarization fixed, and with a single-mode photon throughout. In this limit, relevant quantities scale with $N$ as
\begin{align}
    \cpl \propto N^0, \qquad \rxel_{\alpha} \propto N^{-1/2}, \nonumber \\
    Q^{(p)}_{0,\alpha\beta} \propto N^{-1}, \qquad Q_{\alpha\beta} \propto N. 
    \label{eq:thermodynamic_scaling}
\end{align}
The collective coupling $\cpl$ (Eq.~\eqref{eq:collective_coupling}) remains finite since the zero-point fluctuation $A_0$ scales as $1/\sqrt{V_c}$, and the length scale $\rxel_\alpha \propto 1/\sqrt{\tilde{M}_{\alpha}}$ shrinks as $N^{-1/2}$. As a result, the photon quantum geometric tensor $Q\ph_{0,\alpha\beta}\propto \cpl^2\rxel_{\alpha}\rxel_{\beta}$ is suppressed as $1/N$.

In the thermodynamic limit, the single-mode cavity cannot affect the bulk energy density. This is because the energy of the single-mode cavity scales only subextensively as $N^0$. We can further show that local properties in the ground state are not affected by the cavity photon in the thermodynamic limit, as they can be related to a change in the energy density under a certain perturbation (see SM~\cite{SM}). Correspondingly, the cavity appears in $H_{\text{eff}}$ (Eq~\eqref{eq:Heff_mb}) only through the effective mass, and the photon quantum geometric tensor vanishes as $1/N$ in this limit. 

In contrast, the many-body quantum geometric tensor $Q_{\alpha\beta}$, including the photon contribution $N^2Q\ph\propto N$, remains extensive in $N$. 
The cavity therefore continues to affect the ground state even in the thermodynamic limit, but only through its many-body quantum geometry.
This occurs either through quantum geometric imprinting $N^2Q\ph$ or through $Q^{(ep)}$ by the mass renormalization. 

Below, we will illustrate the effects of the cavity photon in the thermodynamic limit with two examples, along with their manifestation in optical responses. 

\textit{Example: deep potential limit. ---} 
We first consider noninteracting electrons on a one-dimensional lattice with one electron per unit cell and linearly polarized photons ($\theta=0$). When the periodic potential is sufficiently deep, the electrons are localized near the potential minimum in each cell with negligible intercell hopping. Then the system is well approximated by a collection of harmonic oscillators with the electronic Hamiltonian
\begin{align}
    H_e &= \sum_i\qty[\frac{p_i^2}{2m}+\frac{m\omega_0^2x_i^2}{2}].
    \label{eq:localized_model}
\end{align}
Here, $x_i$ is the displacement of the $i$th electron from the potential minimum in cell $i$, and $\omega_0$ is the oscillator frequency. We can solve this problem exactly with the coupling to the cavity to confirm the results from our general theory for $\omega_0\ll \omega_p$. The results below are for $\omega_0\ll \omega_p$. 

\begin{figure}[htbp]
    \centering
    \includegraphics[width=\columnwidth]{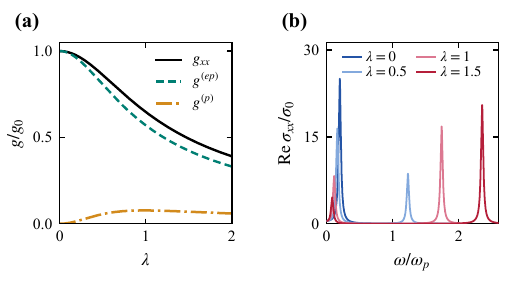}
    \caption{Optical responses in the deep potential limit (Eq.~\eqref{eq:localized_model}) with $\omega_0/\omega_p=0.2$.
    (a) The total many-body quantum metric $g_{xx}$ (black solid), $g^{(p)}$ (orange dash-dotted), and $g^{(ep)}$ (green dashed), normalized by the metric $g_0$ at $\lambda=0$.
    (b) $\Re\sigma_{xx}(\omega)$ for several coupling strengths $\cpl$ with $\sigma_0=ne^2/(m\omega_p)$ and broadening $0.02\omega_p$.}
    \label{fig:ho}
\end{figure}

The many-body quantum metric $g_{xx}=g^{(ep)}_{xx} + N^2g\ph_{xx}$ in this example is 
\begin{align}
    &g^{(ep)}_{xx} =   \frac{\hbar N}{2m}\frac{1}{(1+2\lambda^2)\tilde{\omega}_0}, \quad
    N^2g\ph_{xx} = \frac{\hbar N}{2m}\frac{2\lambda^2}{(1+2\lambda^2)\romegap},
\end{align}
where $\tilde{\omega}_0=\omega_0/\sqrt{1+2\cpl^2}$. $g_{xx}, g^{(ep)}$, and $g\ph$ are plotted in Fig.~\ref{fig:ho}(a). Both terms are extensive, and the quantum metric receives an extensive correction from a finite coupling $\cpl$. $g^{(ep)}$ decreases as $\cpl$ increases due to the increase of the effective mass $\tilde{M}$, while $g\ph$ increases at small $\cpl$. At large $\cpl$, $g\ph$ starts to decrease due to the increase of effective photon frequency $\Omega_p$.

In contrast, the single-particle properties remain unchanged in the thermodynamic limit. For example, the single-electron position variance per particle is given by
\begin{align}
    \frac{1}{N}\sum_i\expval{x_i^2}
    &=\frac{\hbar}{2m\omega_0} + \order{1/N}. \label{eq:localized_local_variance}
\end{align}
Therefore, this quantity is independent of the coupling $\cpl$ in the thermodynamic limit.

Physically, $g_{xx}$ corresponds to the fluctuation of the center-of-mass coordinate $X=\sum_i x_i/N$ as $g_{xx}=N^2\expval{X^2}$, which is distinct from the single-electron position variance (Eq.~\eqref{eq:localized_local_variance}).
The cavity therefore induces coherent and nonlocal correlations across multiple electrons, which contribute to $g_{xx}$ but not to the single-particle variance.

We can also understand the above results in terms of the optical responses with the following sum rule~\cite{souza2000,onishi2024e}:
\begin{align}
    \int_0^\infty\dd\omega\,
    \frac{\sigma^{\rm abs}_{\alpha\beta}(\omega)}{\omega}
    &=\frac{\pi e^2}{\hbar V}Q_{\alpha\beta},
    \label{eq:optical_geometry_sum_rule}
\end{align}
where $\sigma_{\alpha\beta}(\omega)$ is the optical conductivity and its Hermitian part $\sigma^{\rm abs}=(\sigma+\sigma^\dagger)/2$ represents the optical absorption. 
In the above example, $\sigma^{\rm abs}_{xx}(\omega)=\Re\sigma_{xx}(\omega)$ is given by
\begin{align}
    \Re\sigma_{xx}(\omega>0) &= \frac{\pi e^2 \omega}{\hbar V} \qty[g_{xx}^{(ep)}\delta(\omega-\tilde{\omega}_0)+N^2g\ph_{xx}\delta(\omega-\romegap)], \label{eq:ho_sigma}
\end{align}
and is shown in Fig.~\ref{fig:ho}(b). The low-frequency peak at $\omega=\tilde{\omega}_0$ represents the electronic excitation, and its frequency and spectral weight decrease as $\cpl$ increases due to the heavier effective mass $\tilde{M}_x$. The high-frequency peak at $\omega=\romegap$ represents the photon-like excitation due to electron-photon hybridization, whose spectral weight increases with $\cpl$.
From Eq.~\eqref{eq:ho_sigma} and the sum rule~\eqref{eq:optical_geometry_sum_rule}, we can interpret $g^{(ep)}$ as the quantum metric due to the low-energy electronic excitations at $\omega=\tilde{\omega}_0$, and $N^2g\ph$ as the quantum metric due to the photon-like excitations at $\omega=\romegap$.

An interesting limit is the strong coupling limit, $\cpl\to\infty$. In this limit, the system becomes gapless with the excitation energy $\hbar\tilde{\omega}_0\sim 1/\cpl$, but the low-energy excitation does not carry current since the spectral weight in $\Re\sigma_{xx}(\omega)$ at $\omega=\tilde{\omega}_0$ is suppressed as $\sim 1/\cpl^2$. All the spectral weight is exhausted by the high-frequency excitation at $\omega=\romegap \sim \sqrt{2}\lambda\omega_p$. 

\textit{Example: Haldane model. ---}
We next consider the Haldane model~\cite{haldane1988} as an example of a Chern insulator coupled to a circular cavity with $\theta=\pi/4$. At half filling, the occupied band has Chern number $C=1$. We compute the optical conductivity in the thermodynamic limit with the method developed in Ref.~\cite{roman-rocheLinearResponseTheory2025}, and calculate the quantum metric from it through the sum rule~\eqref{eq:optical_geometry_sum_rule}. Circular polarization of the photon preserves the isotropy of the conductivity, $\sigma_{xx}=\sigma_{yy}$ and $\sigma_{yx}=-\sigma_{xy}$. 

\begin{figure}[t]
    \centering
    \includegraphics[width=\columnwidth]{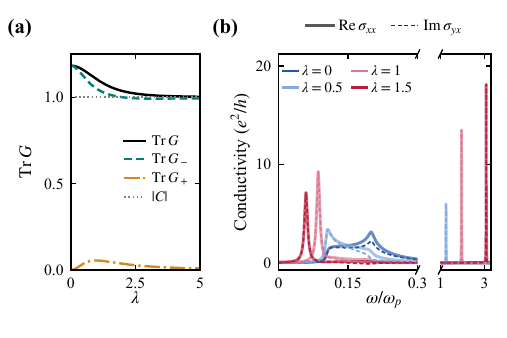}
    \caption{Haldane model in a circular cavity ($\theta=\pi/4$).
    (a) $G=2\pi g/V$, where $V$ is the sample area. The total $\Tr G$ (black) is the sum of the photon-like contribution $\Tr G_+$ (orange dash-dotted) from $\sigma(\omega)$ at $\omega\ge\omega_p$ and the electron-like contribution $\Tr G_-=\Tr(G-G_+)$ (green dashed).
    (b) $\Re\sigma_{xx}$ (solid) and $\Im\sigma_{yx}$ (dashed) for coupling strengths $\lambda=0,0.5,1,1.5$. $\lambda$ is defined by replacing the mass in Eq.~\eqref{eq:collective_coupling} as $m\to\hbar^2/(t_1 a^2)$, where $t_1$ is the nearest-neighbor hopping and $a$ the nearest-neighbor distance. The next-nearest-neighbor hopping is $t_2=0.1t_1$ with hopping phase $\pi/2$, and onsite energies are all equal. The photon frequency is set to be $\hbar\omega_p=10t_1$. See SM~\cite{SM} for more details.}
    \label{fig:haldane_optical_geometry}
\end{figure}

Fig.~\ref{fig:haldane_optical_geometry}(a) shows the calculated many-body quantum metric, normalized by the sample area $V$ as $G_{\alpha\beta}\equiv({2\pi}/{V})g_{\alpha\beta}$. 
Its trace $\Tr G$ monotonically decreases as the coupling increases, as in the above deep potential example. However, at large coupling $\Tr G$ saturates around $1$, consistent with the topological bound by the Chern number $\Tr G\ge |C|$~\cite{roy2014,peotta2015}. 

Fig.~\ref{fig:haldane_optical_geometry}(b) shows the longitudinal absorption $\Re\sigma_{xx}$ and Hall absorption $\Im\sigma_{yx}$. Increasing $\lambda$ shifts the low-frequency electronic absorption downward and reduces the optical gap, while it transfers optical weight to the high-frequency photon-like excitation. The saturation of the lower bound $\Tr G\ge |C|$ implies perfect magneto-circular dichroism with $\Re\sigma_{xx}=|\Im\sigma_{yx}|$~\cite{onishi2024e,dong2023}, which approximately holds at $\cpl\gtrsim 1$ in Fig.~\ref{fig:haldane_optical_geometry}(b).

\textit{Discussion. ---}
As in the above two examples, we expect in general that a spectral weight $\propto N^2\romegap Q\ph_0/V$ is transferred to the photon-like excitation around frequency $\romegap$, suppressing low-frequency optical responses to conserve the total spectral weight~\cite{Kubo1957}. This is consistent with a previous study on optical responses of cavity quantum materials~\cite{rokajWeakenedTopologicalProtection2023}.
This spectral weight therefore provides a route to directly measuring the imprinted quantum metric of cavity quantum materials.

Another quantity closely related to the many-body quantum geometry is the static structure factor $S_{\vec{q}}$, i.e., the equal-time density-density correlation function at wavevector $\vec{q}$. Its $q^2$ coefficient around $q=0$, called the quantum weight, is directly determined by the many-body quantum metric in two-dimensional systems~\cite{onishi2025b}. 

However, the quantum weight and the many-body quantum metric are \textit{not} equal to each other in cavity quantum materials. This is because the structure factor is determined only by the relative motion of the electrons and thus the cavity photon does not necessarily affect it in the thermodynamic limit. We can explicitly confirm that the quantum weight and the quantum metric are not equal in the above example of the harmonic oscillators.

Lastly, we comment on the effect of the photon Berry curvature. We do not expect the photons to change the Chern number of the gapped state in the thermodynamic limit, unless $\cpl$ scales with $N$ (which also results in a Chern number scaling with $N$, see SM~\cite{SM}). This is because the Chern number in the ground state is determined by that of the effective Hamiltonian, in which the photon Berry curvature vanishes as $1/N$. While the photon Berry curvature may induce (non-quantized) Hall conductivity in trivial gapless states, such as those discussed in Ref.~\cite{tokatly2021}, this Hall conductivity is necessarily fragile, as perturbations that open band gap must set the Chern number to zero.

\acknowledgements
The authors are grateful to Yuto Ashida for helpful discussion. YO is supported by Leinweber Foundation. 
TD acknowledges support from the Sloan Research Fellowship.  
This material is based upon work supported by the Air Force Office of Scientific Research under award number FA9550-25-1-0343.

\bibliography{references,ref-to-SM}

\clearpage

\begin{widetext}
\input{SM_setup}

\input{SM_content}
\end{widetext}

\end{document}

%% file: preamble.tex
\usepackage[utf8]{inputenc}
\usepackage[english]{babel}
\babelprovide[import=en]{en} %

\usepackage{amsmath,amssymb,ascmac,fancybox}
\usepackage{color}
\usepackage{graphicx}
\usepackage{url}
\usepackage{siunitx}
\usepackage{bm}
\usepackage{physics}
\usepackage{mathtools}
\usepackage{hyperref}
\usepackage[T1]{fontenc}
\usepackage{ulem}
\usepackage{docmute} %

\graphicspath{figures/}

\newcommand{\ani}[1]{\hat{#1}}
\newcommand{\cre}[1]{\hat{#1}^\dagger}

\renewcommand{\vec}{\vb*}

\newcommand{\cpl}{\lambda}
\newcommand{\cplN}{\lambda}

\newcommand{\ph}{^{(p)}}
\newcommand{\el}{^{(e)}}

%% file: SM_setup.tex
\clearpage
\onecolumngrid %

\setcounter{secnumdepth}{3}
\setcounter{tocdepth}{3}
\setcounter{section}{0}
\setcounter{subsection}{0}
\setcounter{subsubsection}{0}

\renewcommand{\thesection}{S\arabic{section}}
\renewcommand{\thesubsection}{\thesection.\arabic{subsection}}

\renewcommand{\thesubsubsection}{\thesubsection.\arabic{subsubsection}}

\setcounter{equation}{0}
\setcounter{figure}{0}
\setcounter{table}{0}

\renewcommand{\theequation}{S\arabic{equation}}
\renewcommand{\thefigure}{S\arabic{figure}}
\renewcommand{\thetable}{S\arabic{table}}

\makeatletter
\@ifpackageloaded{hyperref}{%
  \renewcommand{\theHsection}{SM.\arabic{section}}
  \renewcommand{\theHsubsection}{\theHsection.\arabic{subsection}}
  \renewcommand{\theHequation}{SM.\arabic{equation}}
  \renewcommand{\theHfigure}{SM.\arabic{figure}}
  \renewcommand{\theHtable}{SM.\arabic{table}}
}{}
\makeatother

\begin{center}
  \large\bfseries
  Supplemental Material for ``Imprinting quantum geometry from cavity photons onto matter''
\end{center}

\makeatletter
\section*{Supplemental contents}\phantomsection\label{sec:supplemental-material}
\begingroup
  \def\l@section{\@dottedtocline{1}{0em}{3em}}
  \def\l@subsection{\@dottedtocline{2}{1.5em}{4em}}
  \def\l@subsubsection{\@dottedtocline{3}{3em}{5em}}
  \@starttoc{smtoc}
\endgroup

\let\SMoriginaladdcontentsline\addcontentsline
\renewcommand{\addcontentsline}[3]{%
  \def\SMext{#1}\def\SMtoc{toc}%
  \ifx\SMext\SMtoc
    \SMoriginaladdcontentsline{smtoc}{#2}{#3}%
  \else
    \SMoriginaladdcontentsline{#1}{#2}{#3}%
  \fi
}
\makeatother

%% file: SM_content.tex
\section{Detailed derivation of the effective Hamiltonian}
Here we present the detailed derivation of the effective Hamiltonian presented in the main text. 

\subsection{Adiabatic approximation}
We start with the total Hamiltonian of the system described in the main text:
\begin{align}
    H &= H_e + \hbar\omega_p(\cre{a}\ani{a}+1/2)
    -\frac{q}{M}\vec{P}\vdot\vec{A}
    +\frac{q^2}{2M}\vec{A}^{\,2}, \label{ap:eq:Htot_1}\\
    H_e &= \sum_{i=1}^N\qty[\frac{\vec{p}_i^2}{2m}+V(\vec{r}_i)]
    +\sum_{i<j}U(\vec{r}_i-\vec{r}_j). \label{ap:eq:He_mb} \\
    \vec{A} &= A_0\qty(\vec{e}\ani{a}+\vec{e}^{\,*}\cre{a}),
    \qquad \vec{e}=(\cos\theta,i\sin\theta). \label{ap:eq:A-a}
\end{align}
Here, $\vec{r}_i$ and $\vec{p}_i$ are the position and momentum of the $i$th electron, $m$ and $e(<0)$ are its mass and charge, $V$ is a periodic potential, and $U$ is a two-body interaction. $\ani{a}$ is the photon annihilation operator that satisfies $\comm{\ani{a}}{\cre{a}}=1$, and $\omega_p$ is the (bare) photon frequency. $\vec{e}$ is the polarization vector, and $A_0=\sqrt{\hbar/(2\epsilon V_c\omega_p)}$ is the zero-point fluctuation of the field.  $\vec{P}=\sum_i\vec{p}_i$ is the momentum of center-of-mass, whose mass and charge are $M=Nm$ and $q=Ne$, respectively. It is convenient to define the dimensionless collective coupling constant $\cpl$ as 
\begin{align}
    \cpl &\equiv \sqrt{\frac{Ne^2 A_0^2}{m\hbar\omega_p}}
\end{align}
We note that $\cpl$ can be rewritten with the plasma frequency of the electron $\omega_{\rm pl}\equiv \sqrt{ne^2/(m\epsilon)}$ as $\cpl = \omega_{\rm pl}/(\sqrt{2}\omega_c) \sqrt{V/V_c}$, where $n=N/V$ is the electron density with $V$ the volume of the material.

We first solve the photon part of the Hamiltonian. By plugging Eq.~\eqref{ap:eq:A-a} into Eq.~\eqref{ap:eq:Htot_1} and applying the Bogoliubov transformation on the photon operators, we can rewrite the Hamiltonian~\eqref{ap:eq:Htot_1} as follows:
\begin{align}
    H &= \sum_{i=1}^N\qty[\frac{(\vec{p}_i-\vec{P}/N)^2}{2m}+V(\vec{r}_i)] + \frac{P_x^2}{2\tilde{M}_x} + \frac{P_y^2}{2\tilde{M}_y} + H_p(\vec{P})\\
    \tilde{M}_{\alpha} &= (1 + 2\cpl^2 |e_{\alpha}|^2) M, \label{ap:eq:H_tot2}
\end{align}
Here, the Hamiltonian of the photons $H_p(\vec{P})$ is given by 
\begin{align}
    H_p(\vec{P}) &= \hbar\romegap(\cre{b}(\vec{P})\ani{b}(\vec{P}) + 1/2), \qquad \hat{b}(\vec{P}) = \hat{b} -\frac{\cpl}{\hbar}(\rxel_x P_x \cos\theta + i \rxel_y P_y \sin\theta), \label{ap:eq:Hp-bp}
\end{align}
where $ \romegap = \omega_p \sqrt{(1 + 2 \cplN^2 \cos^2 \theta)(1 + 2 \cplN^2 \sin^2\theta)}$ is the renormalized photon frequency, $\ani{b} = \ani{a}\cosh r + \cre{a}\sinh r$ is the photon operator after the Bogoliubov transformation with a squeezing parameter $r= (1/4)\log[\tilde{M}_x/\tilde{M}_y]$. $\rxel_{\alpha}$ is the length scale that determines the scale of the quantum geometry of photons we discuss below, and it is defined as 
\begin{align}
    \rxel_{\alpha} &\equiv \sqrt{\frac{\hbar}{\tilde{M}_{\alpha}\romegap}}
\end{align}
$\rxel$ is the scale of the position fluctuation associated with the center-of-mass motion. 

Now we apply the adiabatic approximation to the Hamiltonian~\eqref{ap:eq:H_tot2}, assuming that the renormalized photon frequency $\hbar\romegap$ is much larger than the electronic energy scale. To this end, we consider the unitary transformation $U_p(\vec{P})$ that diagonalizes $H_p(\vec{P})$:
\begin{align}
    U_p^{\dagger}(\vec{P}) H_p(\vec{P}) U_p(\vec{P}) &= \hbar\romegap (\cre{b}\ani{b} + 1/2) 
\end{align}
where $\ani{b}\equiv \ani{b}(\vec{P}=0)$ is $\vec{P}$-independent. For an explicit expression, see Eq.~\eqref{ap:eq:Up}. The unitary transformation $U_p(\vec{P})$ is equivalent to the one proposed in Ref.~\cite{ashida2021}. 

It is important to note that $U_p(\vec{P})$ does not commute with $\vec{r}_i$ and $\vec{r}_i = i\hbar \partial_{\vec{p}_i}$ transforms under $U_p(\vec{P})$ as 
\begin{align}
    \vec{r}_i \to U_p^{\dagger}(\vec{P})\vec{r}_i U_p(\vec{P}) = \vec{r}_i + \vec{\mathcal{A}}\ph (\vec{P}) 
\end{align}
where $\vec{\mathcal{A}}\ph$ is the non-Abelian Berry connection, given by 
\begin{align}
    \vec{\mathcal{A}}\ph &\equiv U_p^{\dagger}i\hbar\nabla_{\vec{P}}U_p \label{ap:eq:non-abel-A}
\end{align}

Applying $U_p(\vec{P})$ to the Hamiltonian~\eqref{ap:eq:H_tot2}, we find 
\begin{align}
    U_p^{\dagger}(\vec{P})H U_p(\vec{P}) &= \sum_{i=1}^N\qty[\frac{(\vec{p}_i-\vec{P}/N)^2}{2m}+V(\vec{r}_i + \vec{\mathcal{A}}\ph(\vec{P}))] + \frac{P_x^2}{2\tilde{M}_x} + \frac{P_y^2}{2\tilde{M}_y} + \hbar\romegap(\cre{b}\ani{b}+1/2)
\end{align}
Since $\hbar\romegap$ is large compared to the other energy scales, we can project the Hamiltonian onto $n$-photon state. We denote the $n$-photon state for mode $\ani{b}$ as $\ket{\wfp_n}$, which satisfies $\cre{b}\ani{b}\ket{\wfp_n}=n\ket{\wfp_n}$. 
The projection onto this state gives the effective Hamiltonian as 
\begin{align}
    H_{\rm eff} &\equiv \mel{\wfp_n}{U_p^{\dagger}H U_p}{\wfp_n} \nonumber \\
    &= \sum_{i=1}^N\qty[\frac{(\vec{p}_i-\vec{P}/N)^2}{2m}+V_{{\rm eff}, n}(\vec{r}_i, \vec{P})] + \frac{P_x^2}{2\tilde{M}_x} + \frac{P_y^2}{2\tilde{M}_y} + \hbar\romegap(n+1/2)
\end{align}
where the effective potential $V_{{\rm eff},n}$ is given by
\begin{align}
    V_{{\rm eff},n} &\equiv \mel{\wfp_n}{V(\vec{r}_i + \vec{\mathcal{A}}\ph(\vec{P}))}{\wfp_n} \label{ap:eq:Veff_mb}
\end{align}

In the next section, we explicitly calculate the effective potential $V_{{\rm eff},n}$ with the quantum geometry of photons. 

\subsection{Quantum geometry of photons and Effective potential}
In this section, we calculate the effective potential with the quantum geometry of photons.

We first define quantum geometric quantities of the photons as follows. We denote the $n$-photon eigenstates of $H_p(\vec{P})$ as $\ket{\wfp_n(\vec{P})}$, whose energy is $E_n=\hbar\romegap(n+1/2)$. The non-Abelian Berry connection is defined as Eq.~\eqref{ap:eq:non-abel-A}. In particular, its diagonal component gives the Abelian Berry connection $\vec{A}\ph_n$ as 
\begin{align}
    \vec{A}\ph_n(\vec{P}) &\equiv \mel{\wfp_n}{\vec{\mathcal{A}}\ph(\vec{P})}{\wfp_n} = \mel{\wfp_n(\vec{P})}{i\hbar\nabla_{\vec{P}}}{\wfp_n(\vec{P})}    
\end{align}
The quantum geometric tensor of a state $\ket{\wfp_n(\vec{P})}$ is defined as 
\begin{align}
    Q\ph_{n,\alpha\beta} &\equiv \hbar^2\mel{\partial_{P_\alpha}\wfp_n(\vec{P})}{(1-P_n)}{\partial_{P_\beta}\wfp_n(\vec{P})} = g\ph_{n,\alpha\beta} - \frac{i}{2}\Omega\ph_{n,\alpha\beta},
\end{align}
where $P_n = \ketbra{\wfp_n(\vec{P})}{\wfp_n(\vec{P})}$ is the projector onto the state $\ket{\wfp_n(\vec{P})}$. The real part and the imaginary part of the quantum geometric tensor define the quantum metric $g\ph_{n}=\Re Q\ph_n$ and the Berry curvature $\Omega\ph_{n}=-2\Im Q\ph_n$.

Let us explicitly calculate these geometric quantities. To this end, the explicit expression for $U_p(\vec{P})$ is useful. Recalling that $\ani{b}(\vec{P})$ is a displacement of $\ani{b}$ (see Eq.~\eqref{ap:eq:Hp-bp}), it is easy to see that $U_p(\vec{P})$ is given by:
\begin{align}
    U_p(\vec{P}) &= D\qty(\frac{\cpl}{\hbar}\qty(\rxel_xP_x\cos\theta + i\rxel_yP_y\sin\theta)) 
    \label{ap:eq:Up} \\
    D(z)&\equiv \exp(z\cre{b}-z^*\ani{b}) 
\end{align}
Here $D(z)$ is the displacement operator for photon mode $\ani{b}$. Some well-known identities are summarized in Sec.~\ref{sec:math}.

From Eq.~\eqref{ap:eq:Up}, we can readily calculate the non-Abelian Berry connection $\vec{\mathcal{A}}\ph(\vec{P})$ and the Abelian Berry connection $\vec{A}\ph_n(\vec{P})$ as 
\begin{align}
    \vec{\mathcal{A}}\ph(\vec{P}) 
    &= \cpl \begin{pmatrix}
        i \rxel_x\cos\theta(\cre{b}-\ani{b}) \\
        -\rxel_y\sin\theta(\cre{b}+\ani{b})
     \end{pmatrix} - \frac{\cpl^2\rxel_x\rxel_y}{2\hbar}\sin(2\theta) (\hat{z}\cross\vec{P})  \label{ap:eq:xi} \\
    \vec{A}\ph_n(\vec{P}) &= -\frac{\cpl^2\rxel_x\rxel_y}{2\hbar}\sin(2\theta) (\hat{z}\cross\vec{P}). \label{ap:eq:abelian_BConn}
\end{align}
The quantum geometric tensor, quantum metric, and Berry curvature are given by 
\begin{align}
    Q\ph_{n} 
    &= \cpl^2 \begin{pmatrix}
        (2n+1)\rxel_x^2\cos^2 \theta & \frac{i}{2}\rxel_x\rxel_y\sin(2\theta) \\
        -\frac{i}{2}\rxel_x\rxel_y\sin(2\theta) & (2n+1)\rxel_y^2\sin^2 \theta
    \end{pmatrix}. \label{ap:eq:QGT_ph} \\
    g\ph_n &= \cpl^2 (2n+1) \begin{pmatrix}
        \rxel_x^2\cos^2 \theta & 0 \\
        0 & \rxel_y^2 \sin^2 \theta
    \end{pmatrix}, \qquad
    \Omega\ph_n = -\cpl^2 \rxel_x\rxel_y \sin(2\theta).
\end{align}

Based on these results, we can easily calculate the effective potential~\eqref{ap:eq:Veff_mb}. Noting that $V(\vec{r}+\vec{\mathcal{A}}\ph) = \sum_{\vec{G}}V_{\vec{G}}e^{i\vec{G}\vdot(\vec{r} + \vec{A}\ph_n)} D(z)$ with $z=-\cpl (G_x\rxel_x\cos\theta + iG_y \rxel_y \sin\theta)$, the effective potential is given by 
\begin{align}
    V_{\rm eff}(\vec{r}, \vec{P}) &= \sum_{\vec{G}}\tilde{V}_{\vec{G}}e^{i\vec{G}\vdot[\vec{r}+\vec{A}\ph_n(\vec{P})]}, \\
    \tilde{V}_{\vec{G}} &= e^{-\vec{G}^{\,T}g\ph_0\vec{G}/2} L_n(\vec{G}^{\,T}g\ph_0\vec{G}) V_{\vec{G}},
\end{align}
where $L_n$ is the ordinary Laguerre polynomial. Note that the quantum metric appearing in $\tilde{V}_{\vec{G}}$ is always that of the ground state $(n=0)$. 

\section{Examples of photon quantum geometry}
In this section, we write down the photon quantum geometric tensor with explicit $\cpl$ dependencies for linearly polarized ($\theta=0$) and circularly polarized ($\theta=\pi/4$) cases.

\subsection{Circularly polarized photons with $\theta=\pi/4$, $\vec{e}=(1, i)/\sqrt{2}$}
For the circularly polarized photons with $\theta=\pi/4$ and $\vec{e}=(1, i)/\sqrt{2}$, we find $r=0$ and
\begin{align}
    \romegap = (1+\cpl^2)\omega_p, \qquad \tilde{M}_x=\tilde{M}_y=(1+\cpl^2)M, \qquad
    \rxel_x=\rxel_y = \frac{1}{1+\cpl^2}\sqrt{\frac{\hbar}{M\omega_p}}
\end{align}
Therefore, the Abelian Berry connection for the $n$-photon state $\vec{A}\ph_n$ is given by
\begin{align}
    \vec{A}\ph_{n} &= -\frac{\cpl^2}{2(1+\cpl^2)^2}\frac{1}{M\omega_p}\hat{z}\cross\vec{P}.
\end{align}
The quantum geometric tensor for the $n$th state as 
\begin{align}
    Q\ph_n &= \frac{\cpl^2}{2(1+\cpl^2)^2}\frac{\hbar}{M\omega_p}\begin{pmatrix}
        n+1/2 & i/2 \\
        -i/2 & n+1/2
    \end{pmatrix} \\
    g\ph_n &= \frac{\cpl^2}{2(1+\cpl^2)^2}\frac{\hbar}{M\omega_p} (n+1/2) I, \qquad \Omega\ph_n = -\frac{\cpl^2}{2(1+\cpl^2)^2}\frac{\hbar}{M\omega_p}.
\end{align}

\subsection{Linearly polarized photon with $\theta=0$, $\vec{e}=(1,0)$}
For the non-chiral, linearly polarized photon with $\vec{e}=(1,0)$ ($\theta=0$), 
\begin{align}
    \romegap = \sqrt{1+2\cpl^2}\omega_p, \qquad \tilde{M}_x=(1+2\cpl^2)M, \qquad
    \rxel_x = \frac{1}{(1+2\cpl^2)^{3/4}}\sqrt{\frac{\hbar}{M\omega_p}} 
\end{align}
while $\tilde{M}_y=M$ and $\rxel_y = \sqrt{\hbar/(M\omega_p)}$ are independent of $\cpl$.  
Then we find 
the Abelian Berry connection and the Berry curvature for the $n$-photon state vanish in this gauge: $\vec{A}\ph_n =\Omega\ph_n=0$. The quantum geometric tensor is finite only for $xx$ component and equal to the quantum metric, given by
\begin{align}
    Q\ph_{n,xx} &= g\ph_{n,xx} 
    = (2n+1) \frac{\cpl^2}{(1+2\cpl^2)^{3/2}}  \frac{\hbar}{M\omega_p}.
\end{align}

\section{Calculation of many-body quantum geometry}
Here we present the detailed calculation of the quantum geometric tensor for the whole states including both the electrons and the photons. 

We define the many-body quantum geometry with the twisted boundary condition. We consider the eigenstate of the Hamiltonian $H$ under the following twisted boundary condition characterized by a wavevector $\vec{\kappa}$:
\begin{align}
    \Psi(\vec{\kappa};\dots, \vec{r}_i + L_{\alpha}\vec{e}_\alpha, \dots) = e^{i\kappa_\alpha L_\alpha} \Psi(\vec{\kappa};\dots, \vec{r}_i, \dots),
\end{align}
where $L_{\alpha}$ is the linear length of the system in the $\alpha=x, y$ direction and $\vec{e}_{\alpha}$ is the unit vector in the $\alpha$ direction. $\vec{\kappa}$ is defined modulo $(2\pi/L_{\alpha})\vec{e}_{\alpha}$. Then we can define an analog of the cell-periodic Bloch wavefunction as 
\begin{align}
    \Phi(\vec{\kappa}; \{\vec{r}_i\}) &= e^{-i\vec{\kappa}\vdot\sum_{i}\vec{r}_i}\Psi(\vec{\kappa}; \{\vec{r}_i\}) = e^{-iN\vec{\kappa}\vdot\vec{R}} \Psi(\vec{\kappa}; \{\vec{r}_i\})
\end{align}
where $\vec{R}=\sum_i \vec{r}_i/N$ is the position of the center of mass for $N$ electrons.
$\Phi(\vec{\kappa})$ is periodic with period $L_{\alpha}\vec{e}_{\alpha}$, and is an eigenstate of $H(\vec{\kappa})$ defined as 
\begin{align}
    H(\vec{\kappa}) &= e^{-iN\vec{\kappa}\vdot\vec{R}}He^{iN\vec{\kappa}\vdot\vec{R}}.
\end{align}
$H(\vec{\kappa})$ is an analog of the Bloch Hamiltonian in band systems. 
Note that by $e^{iN\vec{\kappa}\vdot\vec{R}}$, the center-of-mass momentum $\vec{P}=\sum_i\vec{p}_i$ is shifted as $\vec{P}\to\vec{P}+N\hbar\vec{\kappa}$. With $\Phi(\vec{\kappa})$, we can define the many-body Berry connection and the many-body quantum geometric tensor as 
\begin{align}
    \vec{A}(\vec{\kappa}) &= \mel{\Phi}{i\nabla_{\vec{\kappa}}}{\Phi}, \\
    Q_{\alpha\beta}(\vec{\kappa}) &= \mel{\partial_{\kappa_\alpha} \Phi(\vec{\kappa})}{(1-P(\vec{\kappa}))}{\partial_{\kappa_\beta}\Phi(\vec{\kappa})},
\end{align}
where $P(\vec{\kappa}) = \ketbra{\Phi(\vec{\kappa})}{\Phi(\vec{\kappa})}$. 

Note that $\vec{A}$ has units of length and $Q$ has units of (length)$^2$. Loosely speaking, $\vec{A}$ and $Q$ correspond to $N\vec{R}$ and its variance as $\vec{A}\sim N\vec{R}$, $Q_{\alpha\beta}\sim N^2 (\expval{R_{\alpha}R_{\beta}}-\expval{R_{\alpha}}\expval{R_{\beta}})$. In particular, both $\vec{A}$ and $Q$ are extensive and scale linearly with the number of electrons: $\vec{A}, Q \propto N$, as we will see below. 

To calculate the geometric quantities, let us write down the eigenstate $\ket{\Phi(\vec{\kappa})}$. Under the adiabatic approximation, it is given by 
\begin{align}
    \ket{\Phi(\vec{\kappa})} &= U_p(\vec{P}+N\hbar\vec{\kappa})\ket{\Phi_e(\vec{\kappa})} \ket{\wfp_n} = U_p(\vec{P}+N\hbar\vec{\kappa})\ket{\tilde{\Phi}(\vec{\kappa})},\label{ap:eq:Psi_U}
\end{align}
where $\ket{\tilde{\Phi}(\vec{\kappa})}\equiv\ket{\Phi_e(\vec{\kappa})}\ket{\wfp_n}$, $\ket{\wfp_n}\equiv\ket{\wfp_n(\vec{0})}$ is the $n$-photon state of the mode $\ani{b}(\vec{P}=\vec{0})$ and is independent of the electron state, and $\ket{\Phi_e(\vec{\kappa})}$ is an electronic eigenstate of the effective Hamiltonian $H_{\rm eff}(\vec{\kappa})$ defined by  
\begin{align}
    H_{\rm eff}(\vec{\kappa})&= \sum_{i=1}^N \qty[\frac{(\vec{p}_i-\vec{P}/N)^2}{2m} + V_{\rm eff}(\vec{r}_i, \vec{P}+N\hbar\vec{\kappa})] + \sum_{i<j} U(\vec{r}_i-\vec{r}_j) + \frac{(P_x+N\hbar\kappa_x)^2}{2\tilde{M}_x} + \frac{(P_y+N\hbar\kappa_y)^2}{2\tilde{M}_y}. \label{ap:eq:Heff_k}
\end{align}

The quantum geometric tensor can be calculated as 
\begin{align}
    Q_{\alpha\beta}(\vec{\kappa}) 
    &= \mel{(\partial_{\kappa_{\alpha}} - iN \mathcal{A}_{\alpha}\ph(\vec{P}+N\hbar\vec{\kappa})) \tilde{\Phi}}{(1-\tilde{P})}{(\partial_{\kappa_{\beta}} - iN \mathcal{A}\ph_{\beta}(\vec{P}+N\hbar\vec{\kappa}))\tilde{\Phi}},
\end{align}
where $\tilde{P}=\ketbra{\tilde{\Phi}}{\tilde{\Phi}}$.
Plugging Eqs.~\eqref{ap:eq:xi} and \eqref{ap:eq:abelian_BConn} in, we can further rewrite $Q$ as 
\begin{align}
    Q_{\alpha\beta} &= \mel{D_{\kappa_\alpha}\Phi_e}{(1-P_e)}{D_{\kappa_\beta}\Phi_e} + N^2Q^{(p)}_{n,\alpha\beta} \nonumber \\
    &\equiv Q^{(ep)}_{\alpha\beta} + N^2Q^{(p)}_{n,\alpha\beta}, \label{ap:eq:Q_manybody}
\end{align}
where $D_{\kappa_\alpha}$ is the covariant derivative, given by 
\begin{align}
    D_{\kappa_{\alpha}} &\equiv \partial_{\kappa_{\alpha}} - iN A\ph_{n,\alpha}(\vec{P}+N\hbar\vec{\kappa}),
\end{align}
$P_e=\ketbra{\Phi_e}{\Phi_e}$, and $Q^{(p)}_{n,\alpha\beta}$ is the quantum geometric tensor of the photon, given by Eq.~\eqref{ap:eq:QGT_ph}. For $n=0$, Eq.~\eqref{ap:eq:Q_manybody} reduces to Eq.~\eqref{eq:mbQ} in the main text.

\section{Proof that the Chern number is equal to that of the effective Hamiltonian}
Here we provide a proof that the Chern number of the full Hamiltonian $H$ is equal to that of the effective Hamiltonian. 

To show this, it is useful to explicitly calculate the Berry connection and the Berry curvature. 
With Eq.~\eqref{ap:eq:Psi_U} and the non-Abelian Berry connection~\eqref{ap:eq:Psi_U}, the Berry connection of $\ket{\Phi(\vec{\kappa})}$ can be written as 
\begin{align}
    \vec{A}(\vec{\kappa}) 
    &= N \mel{\tilde{\Phi}}{\vec{\mathcal{A}}\ph(\vec{P}+N\hbar\vec{\kappa})}{\tilde{\Phi}} + \vec{A}^{(e)}(\vec{\kappa}),
\end{align}
where $\vec{A}\el(\vec{\kappa})=\mel{\Phi_e(\vec{\kappa})}{i\nabla_{\vec{\kappa}}}{\Phi_e(\vec{\kappa})}$ is the Berry connection of the electronic ground state $\ket{\Phi_e(\vec{\kappa})}$ of the effective Hamiltonian~\eqref{ap:eq:Heff_k}. 
By plugging Eq.~\eqref{ap:eq:xi} in, $\vec{A}(\vec{\kappa})$ can be written as
\begin{align}
    \vec{A}(\vec{\kappa}) &=  -\frac{N\cpl^2\rxel_x\rxel_y}{2\hbar}\sin(2\theta) \hat{z}\cross\expval{\vec{P} + N\hbar\vec{\kappa}}_e + \vec{A}^{(e)}(\vec{\kappa}),
\end{align}
where $\expval{\dots}_{e}=\mel{\Phi_e(\vec{\kappa})}{\dots}{\Phi_e(\vec{\kappa})}$. Therefore, the Berry curvature $\Omega=(\nabla_{\vec{\kappa}}\times\vec{A})_z$ is given by 
\begin{align}
    \Omega(\vec{\kappa}) &=-\frac{N\cpl^2\rxel_x\rxel_y}{2\hbar}\sin(2\theta) \nabla_{\vec{\kappa}} \vdot \expval{\vec{P}+N\hbar\vec{\kappa}}_{e} + \Omega\el(\vec{\kappa}). \label{ap:eq:BerryCurv}
\end{align}

The Chern number is given by the integral of $\Omega(\vec{\kappa})$ over $\vec{\kappa}\in[-\pi/L_x, \pi/L_x]\times[-\pi/L_y, \pi/L_y]$. 
Since $\ket{\Phi_e(\vec{\kappa})}$ and $\ket{\Phi_e(\vec{\kappa}+(2\pi/L_{\alpha})\vec{e}_\alpha)}$ are related as $\ket{\Phi_e(\vec{\kappa}+(2\pi/L_{\alpha})\vec{e}_\alpha)} = e^{-2\pi iNR_\alpha/L_\alpha}\ket{\Phi_e(\vec{\kappa})}$, it is straightforward to show that $\expval{\vec{P}+N\hbar\vec{\kappa}}_{e}$ is a periodic function of $\vec{\kappa}$ with period given by $(2\pi/L_\alpha)\vec{e}_{\alpha}$. Therefore, after the integration of $\Omega(\vec{\kappa})$, the first term in Eq.~\eqref{ap:eq:BerryCurv} vanishes. As a result, we find the Chern number $C$ identical to the one given by $\Omega\el$, i.e., the Chern number of the effective Hamiltonian:
\begin{align}
    C &= C^{(e)} \equiv \int\frac{\dd^2\kappa}{2\pi}\Omega^{(e)}(\vec{\kappa}).
\end{align}

\section{Local properties in the thermodynamic limit}
Here we show that the coupling to the single-mode cavity photon does not affect the single-electron properties for a gapped unique ground state. 

We rewrite the original Hamiltonian~\eqref{ap:eq:Htot_1} with the coupling $\cpl$ as 
\begin{align}
    H(\cpl, N) &= H_e + \hbar\omega_p(\cre{a}\ani{a}+1/2) + H'(\cpl, N), \qquad H'(\cpl, N) = \hbar\omega_p\cpl\qty[\frac{\vec{P}\vdot\vec{e}}{\sqrt{N}}(\ani{a}+\cre{a}) +\frac{\cpl}{2}(\ani{a}+\cre{a})^{2}]
\end{align}
Here we explicitly show $\cpl$- and $N$-dependence of $H$. $H$ depends on $\cpl$ only through $H'$, and $H_e$ does not depend on $\cpl$. We will consider the change by finite coupling $\cpl$. 

Importantly, $H'(\cpl, N)$ is $\order{N^0}$, assuming that $\expval{\vec{P}^2}=\order{N}$. Therefore, the effect of $H'(\cpl, N)$ is subextensive and does not affect the energy density in the thermodynamic limit. Below, we provide a more precise argument for this.  

Let us first show that the energy density does not change by finite $\cpl$ in the thermodynamic limit defined in the main text. We use the variational principle. Let us denote the total ground state energy for $N$ electrons at coupling $\cpl$ as $E(\cpl, N)$, and the corresponding ground state as $\ket{\Psi(\cpl, N)}$. From the variational principle for a unique gapped ground state, we find 
\begin{align}
    E(\cpl, N) \le \mel{\Psi(0, N)}{H(\cpl, N)}{\Psi(0, N)} = E(0, N) + \order{N^0}
\end{align}
where we have used $H'=\order{N^0}$. Similarly, we find $E(0, N) \le E(\cpl, N) - \order{N^0}$. Dividing them with $N$, we find the energy per particle does not change by coupling $\cpl$ in the thermodynamic limit:
\begin{align}
    \frac{E(\cpl, N)}{N} = \frac{E(0,N)}{N} + \order{1/N}
\end{align}

Now we show that the single-particle properties in the thermodynamic limit are not affected. We consider a sum of local operators $\hat{A}$:
\begin{align}
    \hat{A} = \sum_{\vec{R}} f_{\vec{R}}. \label{ap:eq:A}
\end{align}
where $f_{\vec{R}}$ is a local operator around a unit cell at position $\vec{R}$. 
We assume that $\hat{A}$ represents an extensive quantity, i.e., $\expval{\hat{A}}=\order{N}$. For example, a single-particle operator $\hat{A}=\sum_i f(\vec{r}_i, \vec{p}_i)$ satisfies this condition. We will show that $\expval{\hat{A}}/N$ is the same at finite $\cpl$ and at $\cpl=0$ in the thermodynamic limit, namely, 
\begin{align}
    \frac{\expval{\hat{A}}_{\cpl, \alpha, N}}{N} = \frac{\expval{\hat{A}}_{0, \alpha, N}}{N} + \order{1/N}. \label{ap:eq:single-particle_density}
\end{align}

We show Eq.~\eqref{ap:eq:single-particle_density} by generalizing the above argument for the energy density. To this end, we consider the following family of Hamiltonians:
\begin{align}
    H(\cpl, \alpha, N) \equiv H(\cpl, N) + \alpha \hat{A}
\end{align}
and we denote the ground state of $H(\cpl, \alpha, N)$ as $\ket{\Psi(\cpl, \alpha, N)}$, the ground-state energy as $E(\cpl, \alpha, N)$. With this Hamiltonian, we can show with the Hellmann-Feynman theorem that the ground-state expectation value of $\hat{A}$ is given by the derivative of the energy:
\begin{align}
    \expval{\hat{A}}_{\cpl, \alpha, N} &= \pdv{\alpha} E(\cpl, \alpha, N)
\end{align}
where $\expval{\dots}=\mel{\Psi(\cpl, \alpha, N)}{\dots}{\Psi(\cpl, \alpha, N)}$. 
Noting that the difference $H(\cpl, \alpha, N)-H(0, \alpha, N)=\order{1}$, the straightforward generalization of the above arguments shows 
\begin{align}
    \frac{E(\cpl, \alpha, N)}{N} &= \frac{E(0, \alpha, N)}{N} + \order{1/N}  
\end{align}
By taking the derivative with respect to $\alpha$, we find the desired result~\eqref{ap:eq:single-particle_density}. 

The above argument does not apply to, for example, the center-of-mass position fluctuation, $A=(\sum_i x_i)^2$. This quantity is neither a single-particle property nor a local quantity, with the number of terms scaling as $\order{N^2}$. Therefore, the quantity $(\sum_i x_i)^2$ can be affected by the cavity photons even in the thermodynamic limit, as we demonstrate explicitly in the main text with the deep-potential limit example.

\section{Single-particle cases}\label{sec:single_electron}
In this section, we present the results for single electron, $N=1$. 
At $N=1$, the effective Hamiltonian~\eqref{eq:Heff_mb} reduces to a single-electron Hamiltonian with an effective mass and an effective potential. The many-body quantum geometry~\eqref{eq:mbQ} reduces to a single-electron quantum geometry, which includes both the photon quantum geometry and the covariant geometry of the electron's state.

At $N=1$, $\vec{P}=\vec{p}$, $M=m$, and $\cpl=\sqrt{e^2A_0^2/(m\hbar\omega_p)}$. The renormalized center-of-mass masses become single-electron effective masses,
\begin{align}
    \tilde{m}_x &= m(1+2\cpl^2\cos^2\theta), \nonumber\\
    \tilde{m}_y &= m(1+2\cpl^2\sin^2\theta). \label{eq:m_eff}
\end{align}
For $V=0$, the periodic part of the electron-photon state depends on $\vec{k}=\vec{p}/\hbar$ only through $\ket{\wfp_n(\vec{p})}$, and its quantum geometric tensor is simply $Q^{(p)}_n$. Thus, a free electron acquires a nontrivial quantum metric and, for elliptical or circular polarization, Berry curvature. The lengths $\rxel_\alpha=\sqrt{\hbar/(\tilde{m}_\alpha\romegap)}$ now characterize the dressing of one electron. For an isolated band, the quantum metric characterizes the intrinsic position spread of electronic wavepackets~\cite{marzari1997}.

For a periodic potential and the photon ground sector, Eq.~\eqref{eq:Heff_mb} reduces to
\begin{align}
    H_{\rm eff} &= \frac{p_x^2}{2\tilde{m}_x}
    +\frac{p_y^2}{2\tilde{m}_y}+V_{\rm eff}(\vec{r},\vec{p}),
    \label{ap:eq:Heff}\\
    V_{\rm eff}(\vec{r},\vec{p})
    &=\sum_{\vec{G}} V_{\vec{G}}
    e^{-\vec{G}^{\,T}g_0^{(p)}\vec{G}/2}
    e^{i\vec{G}\vdot[\vec{r}+\vec{A}_0^{(p)}(\vec{p})]}.
    \label{ap:eq:Veff}
\end{align}
For each relevant Fourier component, a sufficient small-displacement estimate for suppressing photon-sector mixing is
\begin{align}
    \frac{|V_{\vec{G}}|}{\hbar\romegap}
    \sqrt{\vec{G}^{\,T}g_0^{(p)}\vec{G}}\ll1.
    \label{eq:ad_cond}
\end{align}
The approximation requires the combined transitions from the relevant Fourier components to remain small.

Let $\ket{u_e(\vec{k})}$ be a normalized eigenstate of the effective Bloch Hamiltonian $H_{\rm eff}(\vec{k})=e^{-i\vec{k}\vdot\vec{r}}H_{\rm eff}e^{i\vec{k}\vdot\vec{r}}$. The corresponding dressed Bloch state is
\begin{align}
    \ket{\Phi(\vec{k})}
    &=U_p(\vec{p}+\hbar\vec{k})\ket{u_e(\vec{k})}\ket{\wfp_0},
    \label{eq:Psi_U}
\end{align}
and its geometric tensor follows from Eq.~\eqref{eq:mbQ} at $N=1$. 

Below, we discuss two examples: 1D system with linearly polarized photons, and 2D system with square lattice potential coupled to circularly polarized photons. 

\subsection{1D system with linearly polarized photons}
As a simple example, we first consider a system interacting with linearly polarized photons ($\theta=0$). We consider a one-dimensional system with a potential given by 
\begin{align}
    V(x) &= V_0 \cos(Gx), \label{eq:1d_pot}
\end{align}
where $G$ is the reciprocal lattice vector. While the theory developed above is for two-dimensional systems, we can easily extend the results to one-dimensional systems. 
We show that the bandwidth and the band gap can be controlled with the cavity photon. 

For the linearly polarized light with $\theta=0$, the photon frequency is renormalized as $\romegap=\omega_p\sqrt{1+2\cpl^2}$, and the effective mass is given by 
\begin{align}
    \tilde{m}_x &= (1+2\cpl^2)m, \label{eq:eff_mass_1d}
\end{align}
The adiabatic condition reduces to 
$\frac{V_0 E_G^{1/2}}{(\hbar\omega_p)^{3/2}} \frac{\cpl}{(1+2\cpl^2)^{5/4}}  \ll 1$ with $E_G=\hbar^2G^2/(2m)$,
and the quantum geometric tensor of the photon is finite only for $xx$-component and is given by 
\begin{align}
    Q\ph_{xx} = g\ph_{xx} &= \frac{\hbar}{m\omega_p}\frac{\cpl^2}{(1+2\cpl^2)^{3/2}}. \label{eq:metric}
\end{align}
The effective potential is given by 
\begin{align}
    V_{\rm eff}(x) &= \tilde{V}_0\cos(Gx), \quad \tilde{V}_0=e^{-G^2 g^{(p)}_{xx}/2}V_{0}. \label{eq:eff_pot_1d}
\end{align}

From Eq.~\eqref{eq:eff_mass_1d}, we expect that the photon reduces the bandwidth by renormalizing the mass. In addition, Eq.~\eqref{eq:eff_pot_1d} shows that the photon's quantum metric suppresses the effective potential. 

An illustrative limit is the small $V_0$ limit, where we can understand the band dispersion with the nearly free electron picture. In this limit, the bandwidth $W$ is determined by the effective mass and roughly given by $W\approx \hbar^2 G^2/(8\tilde{m}_x)$. On the other hand, the band gap is determined by the quantum metric through the effective potential; the band gap $\Delta$ is located at the Brillouin zone edge, $k=\pm G/2$, and is approximately given by the strength of the effective potential: $\Delta \approx \tilde{V}_{0}$, which depends on the photon's quantum metric. Interestingly, while the bandwidth is monotonically decreasing with $\cpl$, the energy gap $\Delta$ changes nonmonotonically with $\cpl$. This is because the quantum metric (Eq.~\eqref{eq:metric}) depends nonmonotonically on $\cpl$.

\begin{figure}
    \centering
    \includegraphics{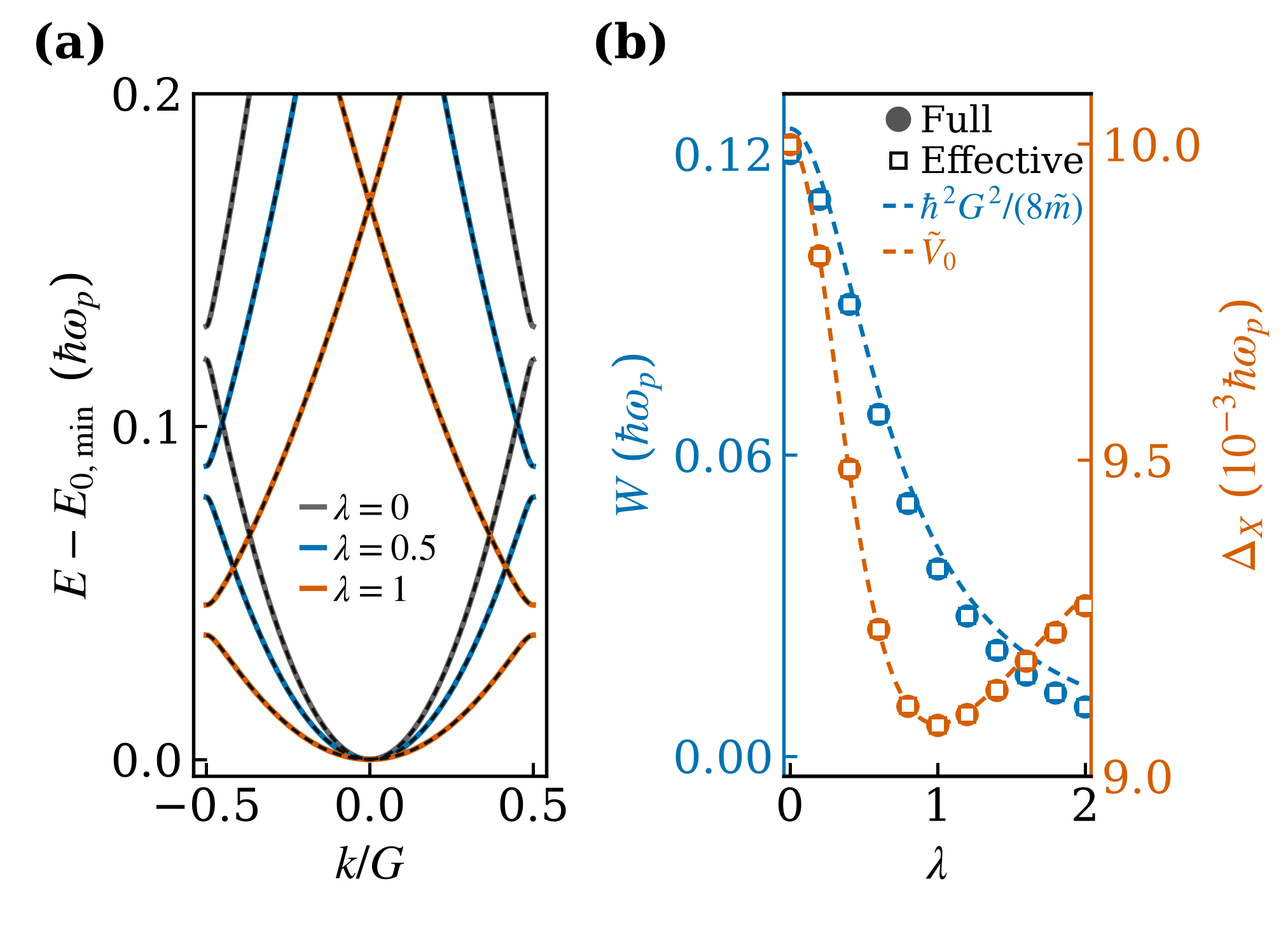}
    \caption{One-dimensional system with potential~\eqref{eq:1d_pot} coupled to cavity photon. (a) The band dispersion for coupling $\lambda=0, 0.5, 1.0$. The solid (dashed) line is the dispersion calculated from the full (effective) Hamiltonian. (b) The bandwidth of the lowest band $W$ and the band gap at $k=G/2$, $\Delta_X$, between the lowest and the second lowest bands as a function of the coupling $\lambda$. The closed circle (open square) is from the full (effective) Hamiltonian. The dashed lines are the estimates from the nearly free electron model. }
    \label{fig:1d}
\end{figure}

The band dispersion for small $V_0/(\hbar\omega_p)=0.01$ at several coupling strengths $\lambda$ is shown in Fig.~\ref{fig:1d}(a). The dispersion calculated from the full and effective Hamiltonians match well. The bandwidth $W$ and the band gap $\Delta$ are shown in panel (b). In particular, the band gap $\Delta$ shows a nonmonotonic behavior with $\lambda$, as we expected.

\subsection{Chern band from a trivial system induced by chiral photons}
As another example, let us consider two-dimensional systems interacting with chiral photons. We consider a simple square lattice potential given by 
\begin{align}
    V(\vec{r}) &= - 2V_0(\cos(Gx) + \cos(Gy)).
\end{align}
Without photons, this system does not break time-reversal symmetry and hence the bands are topologically trivial. We show that imprinting the Berry curvature from chiral photons can turn a trivial band into a Chern band. 

As the photon, here we consider a circularly polarized photon with $\theta=\pi/4$. Being circularly polarized, it breaks time-reversal symmetry. The renormalized photon frequency is given by $\romegap = \omega_p(1+\cpl^2)$ and the effective mass is isotropic in this case as $\tilde{m}=\tilde{m}_x=\tilde{m}_y=(1+\cpl^2)m$. 
The photon's quantum geometry is given by 
\begin{align}
    g\ph_0 &= \frac{\hbar}{2m\omega_p}\qty(\frac{\cpl}{1+\cpl^2})^2 I, \\
    \Omega\ph &= - \frac{\hbar}{m\omega_p}\qty(\frac{\cpl}{1+\cpl^2})^2.
\end{align}
Here $I$ is the two-dimensional identity matrix, and below $g^{(p)}$ in a scalar exponent denotes either diagonal component of this isotropic metric. The adiabatic condition is 
    $\frac{V_G E_G^{1/2}}{(\hbar\omega_p)^{3/2}} \frac{\cpl}{(1+\cpl^2)^2}  \ll 1$.
The effective Hamiltonian can be written as
\begin{align}
    H_{\rm eff} &= \frac{\vec{p}^{\,2}}{2\tilde{m}}
    +\tilde{V}(\vec{r},\vec{p}), \qquad
    \tilde{V}(\vec{r},\vec{p})=-2\tilde{V}_0\bigl\{\cos[G(x+A_{0x}^{(p)}(\vec{p}))]+\cos[G(y+A_{0y}^{(p)}(\vec{p}))]\bigr\}, \label{eq:Heff_chern}
\end{align}
where $\tilde{V}_0 = e^{- g\ph G^2/2} V_0$ is the effective potential strength and the Abelian Berry connection can be chosen as $\vec{A}\ph_0=(\Omega\ph/(2\hbar))(-p_y, p_x)$.

We can show that a band given by $H_{\rm eff}$~\eqref{eq:Heff_chern} hosts a nonzero Chern number, assuming that the band gap of $H_{\rm eff}$ is finite. Indeed, the effective Hamiltonian~\eqref{eq:Heff_chern} is equivalent to the Bloch Hamiltonian introduced in Ref.~\cite{tan2024}, which has been shown to have a Chern band.
More specifically, we can show the following relation between Chern numbers with different parameters $\Omega\ph$ in the same manner as Ref.~\cite{tan2024}:
\begin{align}
    C[\Omega\ph + 2\pi/G^2] &= C[\Omega\ph]-1.
\end{align}
When $\Omega\ph=0$, the Hamiltonian $H_{\rm eff}$ is obviously time-reversal symmetric, and the Chern number at $\Omega\ph=0$ should be zero. Therefore, when $\Omega\ph=2\pi n/G^2$ with integer $n$, the Chern number should be $-n$:
\begin{align}
    C[\Omega\ph=2\pi n/G^2] = -n.
\end{align}
Note, however, that the band gap of the system can vanish depending on $g\ph$. For example, if $g\ph$ is very large, we expect that the periodic potential effectively vanishes and the system reduces to a free electron gas, which is gapless. Then the result on the Chern number in this section is no longer justified. 

\begin{figure}
    \centering
    \includegraphics{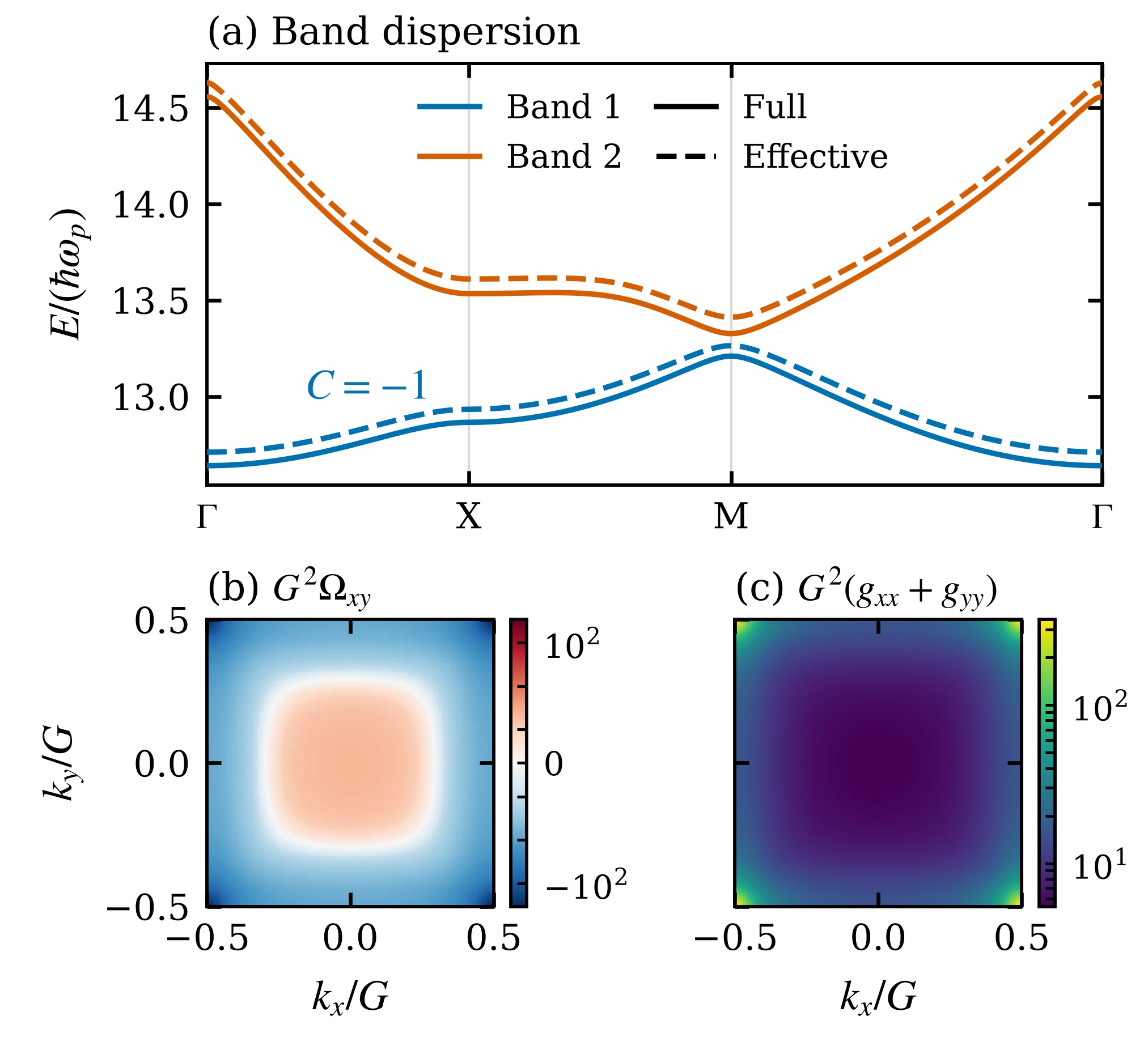}
    \caption{Chern band from two-dimensional square lattice and chiral photons. (a) The band dispersion for the two lowest bands calculated from the full and the effective Hamiltonians. The lowest band has a Chern number $C=-1$. (b,c) The Berry curvature (b) and the quantum metric (c) of the lowest band. The used parameters are: $V_0=2.0, E_G=50.0, \hbar\omega_p=1.0, \lambda=5.0, \theta=\pi/4$.}
    \label{fig:2d_chern}
\end{figure}

We confirm that the lowest band is a Chern band with $C=-1$ at parameters $V_0=2.0, E_G=50.0, \hbar\omega_p=1.0, \lambda=5.0, \theta=\pi/4$. The band dispersion and the quantum geometric quantities are shown in Fig.~\ref{fig:2d_chern}.  

\subsection{Control through photon number}
\begin{figure}
    \centering
    \includegraphics{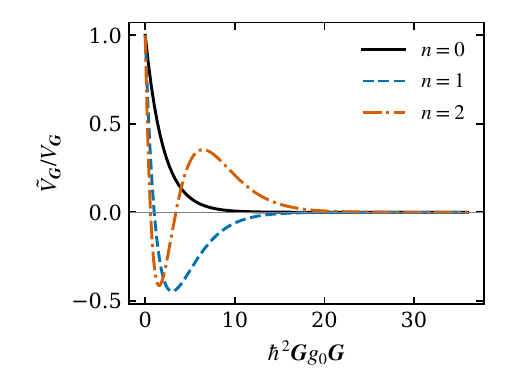}
    \caption{Photon-number dependence of the effective single-electron potential. The form factor $\tilde{V}_{\vec{G}}^{(n)}/V_{\vec{G}}=e^{-t_{\vec{G}}/2}L_n(t_{\vec{G}})$ depends on $t_{\vec{G}}=\vec{G}^{\,T}g_0^{(p)}\vec{G}$ and photon number $n$.}
    \label{fig:V_eff}
\end{figure}

The same projection can be performed in a fixed excited photon sector $n>0$, provided transitions out of that sector remain negligible. Define $t_{\vec{G}}=\vec{G}^{\,T}g_0^{(p)}\vec{G}$, using the photon ground-state metric. The Fourier coefficient of the effective potential in sector $n$ is
\begin{align}
    \tilde{V}_{\vec{G}}^{(n)}
    &=V_{\vec{G}}e^{-t_{\vec{G}}/2}L_n(t_{\vec{G}}),
    \label{eq:photon_number_form_factor}
\end{align}
where $L_n$ is the Laguerre polynomial of order $n$; the Berry-connection phase is the same as in Eq.~\eqref{ap:eq:Veff}. At $n=0$, the form factor simply suppresses the potential. For $n>0$, its nodes allow selected Fourier components to vanish or change sign. Photon number therefore provides an additional control beyond the coupling strength and polarization. Figure~\ref{fig:V_eff} shows the form factors for $n=0,1,2$ as functions of the dimensionless variable $t_{\vec{G}}$.

\section{Details of calculation for Haldane model}
In this section, we present the details of the calculation for Haldane model, presented in the main text. 

\subsection{Model}
We consider Haldane model~\cite{haldane1988} with spinless electrons at half filling (one electron per honeycomb unit cell) at zero temperature. Let $a$ be the nearest-neighbor distance and $t_1>0$ the nearest-neighbor hopping. The three bond vectors are
\begin{equation}
 \bm\delta_1=a(0,-1),\quad
 \bm\delta_2=a(\sqrt3/2,1/2),\quad
 \bm\delta_3=a(-\sqrt3/2,1/2).
\end{equation}
Define $\bm a_1=\bm\delta_2-\bm\delta_1$,
$\bm a_2=\bm\delta_3-\bm\delta_1$, and oriented next-neighbor vectors
$\bm b_j=(\bm a_1,\bm a_2-\bm a_1,-\bm a_2)$.
The unit-cell area is $A_c=3\sqrt3 a^2/2$, the sample area is $V=N A_c$, and the electron density is $n=N/V=1/A_c$.
The Bloch Hamiltonian is
\begin{align}
 h(\bm k)&=d_0(\bm k)\mathbf{1}+
 \begin{pmatrix}d_z(\bm k)&f(\bm k)\\f(\bm k)^*&-d_z(\bm k)\end{pmatrix},\\
 f(\bm k)&=t_1\sum_j e^{i\bm k\cdot\bm\delta_j},\qquad
 d_0(\bm k)=2t_2\cos\phi\sum_j\cos(\bm k\cdot\bm b_j),\\
 d_z(\bm k)&=M_s-2t_2\sin\phi\sum_j\sin(\bm k\cdot\bm b_j).
\end{align}
Here $M$ represents the onsite potential, and $\phi$ is the phase for next-neighbor hopping. 

We define the dimensionless coupling by replacing the mass with its lattice analog $m_{\rm lat}$ as
\begin{equation}
 \lambda\equiv
 \sqrt{\frac{N e^2 A_0^2}{\hbar\omega_p m_{\rm lat}}}, \qquad m_{\rm lat}\equiv\frac{\hbar^2}{t_1a^2}.
 \label{eq:lattice_coupling}
\end{equation}

The defaults are
\begin{equation}
 \frac{t_2}{t_1}=0.1,\quad \phi=\frac{\pi}{2},\quad M_s=0,\quad
 \frac{\hbar\omega_p}{t_1}=10.
 \label{eq:parameters}
\end{equation}

\subsection{Linear response theory}
We calculate the optical conductivity by applying the linear response theory for the cavity quantum materials, developed in Ref.~\cite{roman-rocheLinearResponseTheory2025}. Here we summarize the formula used in this work, with a brief argument to motivate the formula. 

We consider the thermodynamic limit, $N\to \infty$, defined in the main text. In this limit, the optical conductivity of the electrons coupled to single-mode cavity can be calculated from the responses without the coupling between the electrons and the photons~\cite{roman-rocheLinearResponseTheory2025}. The optical conductivity in the presence of the cavity photons is given by 
\begin{align}
    \sigma(\omega) &= \qty[1 + \sigma_0(\omega)Z(\omega)]^{-1}\sigma_0(\omega) \label{ap:eq:conductivity}
\end{align}
Here, $\sigma_0(\omega)$ is the bare optical conductivity of the electrons without the cavity. For a polarization vector $\vec{e}=(\cos\theta, i\sin\theta)$, $Z(\omega)$ is given by 
\begin{align}
    Z(\omega) &= \frac{2i\omega_+ V A_0^2}{\hbar(\omega_p^2 - \omega_+^2)} \begin{pmatrix}
        \omega_p \cos^2\theta & -i\omega_+ \sin\theta\cos\theta \\
        i\omega_+ \sin\theta\cos\theta & \omega_p \sin^2\theta
    \end{pmatrix} 
    \label{ap:eq:impedance}
\end{align}
where $V$ is the volume of the material and $n=N/V$ is the electron density. $\omega_+=\omega+i0_+$ is the frequency with an positive infinitesimal imaginary part. 

The formula~\eqref{ap:eq:conductivity} can be understood as follows. 
The total current when an external electric field $\vec{E}_{\rm ext}$ should satisfy the following relation:
\begin{align}
    \vec{J}(\omega) = \sigma_0\qty(\vec{E}_{\rm ext} + \vec{E}_{\rm cav}) \label{ap:eq:J_tot} 
\end{align}
Here, $\vec{E}_{\rm cav}$ is the induced field of the cavity due to the total current $\vec{J}(\omega)$, and should be determined self-consistently with $\vec{J}(\omega)$ so that it satisfies the following relation:
\begin{align}
    \vec{J}_{\rm ext}(\omega) &= Z(\omega) \vec{E}_{\rm cav} \label{ap:eq:J_Z}
\end{align}
Here $Z(\omega)$ is the impedance of the bare single-mode cavity. $Z(\omega)$ can be calculated with Hamiltonian $H=\hbar\omega_p(\cre{a}\ani{a}+1/2) - V\vec{J}_{\rm ext}(t)\vdot\vec{A}$ and treating $\vec{J}_{\rm ext}$ as a perturbation. We can show that $Z$ calculated in this way coincides with the above expression of $Z$~\eqref{ap:eq:impedance}. Plugging Eq.~\eqref{ap:eq:J_Z} into Eq.~\eqref{ap:eq:J_tot} and solving it for $\vec{J}(\omega)$, we obtain the total optical conductivity~\eqref{ap:eq:conductivity}. 

Another equivalent way to understand the formula~\eqref{ap:eq:conductivity} is to view it in terms of the resistivity. By taking the inverse of Eq.~\eqref{ap:eq:conductivity}, we find 
\begin{align}
    \rho(\omega) &= \rho_0(\omega) + Z(\omega)
\end{align}
where $\rho=\sigma^{-1}$ and $\rho_0=\sigma_0^{-1}$ are the resistivity (or impedance) corresponding to $\sigma$ and $\sigma_0$. In this way, we can understand the total resistivity of cavity quantum materials as the sum of each resistivity (impedance) of the material and the cavity.

\section{Mathematical formulas} \label{sec:math}
\subsection{Displacement operator}
Consider a bosonic operator $\ani{a}$ that satisfies $\comm{\ani{a}}{\cre{a}}=1$. The displacement operator for $\ani{a}$ is defined as
\begin{align}
    D(z) = e^{z\cre{a}-z^*a}.
\end{align} 
$D(z)$ is a unitary operator that displaces $\ani{a}$ by $z$:
\begin{align}
    D(z)^{\dagger} \ani{a} D(z) = \ani{a} + z
\end{align}
For this operator, the following identity holds:
\begin{align}
    D(z) = e^{-|z|^2/2}e^{z\cre{a}} e^{-z^* a}.
\end{align}
The expectation value in the $n$-photon state is 
\begin{align}
    \mel{n}{D(z)}{n} &= e^{-|z|^2/2} L_n(|z|^2),
\end{align}
where $L_n$ is the ordinary Laguerre polynomial. In particular, for $n=0$, 
\begin{align}
    \mel{0}{D(z)}{0} &= e^{-|z|^2/2}.
\end{align}

Note that, at large $|z|$, $\mel{n}{D(z)}{n}$ behaves as 
\begin{align}
    \mel{n}{D(z)}{n} \sim \frac{(-1)^n|z|^{2n}}{n!} e^{-|z|^2/2}.
\end{align}
On the other hand, at small $|z|$, 
\begin{align}
    \mel{n}{D(z)}{n} 
    = 1-(n+1/2)|z|^2 + \order{|z|^4}.
\end{align}

\subsection{Ordinary Laguerre polynomial}
\begin{align}
    L_n(x) &= \sum_{k=0}^n \frac{(-1)^k}{k!} \binom{n}{k}x^k.
\end{align}

%% file: ref-to-SM.bib
@misc{SM,
    note = {See \hyperref[sec:supplemental-material]{Supplemental Material} for a detailed discussion of the single-electron limit and a detailed derivation of the effective Hamiltonian.}
}


%% file: references.bib
@article{appugliese2022,
  title = {Breakdown of Topological Protection by Cavity Vacuum Fields in the Integer Quantum {{Hall}} Effect},
  author = {Appugliese, Felice and Enkner, Josefine and {Paravicini-Bagliani}, Gian Lorenzo and Beck, Mattias and Reichl, Christian and Wegscheider, Werner and Scalari, Giacomo and Ciuti, Cristiano and Faist, J{\'e}r{\^o}me},
  year = 2022,
  month = mar,
  journal = {Science},
  volume = {375},
  number = {6584},
  pages = {1030--1034},
  doi = {10.1126/science.abl5818},
  urldate = {2025-01-22},
}

@article{ashida2021,
  title = {Cavity {{Quantum Electrodynamics}} at {{Arbitrary Light-Matter Coupling Strengths}}},
  author = {Ashida, Yuto and {\.I}mamo{\u g}lu, Ata{\c c} and Demler, Eugene},
  year = 2021,
  month = apr,
  journal = {Physical Review Letters},
  volume = {126},
  number = {15},
  pages = {153603},
  publisher = {American Physical Society},
  doi = {10.1103/PhysRevLett.126.153603},
  urldate = {2026-09-16},
}

@article{ashidaQuantumElectrodynamicControl2020,
  title = {Quantum {{Electrodynamic Control}} of {{Matter}}: {{Cavity-Enhanced Ferroelectric Phase Transition}}},
  shorttitle = {Quantum {{Electrodynamic Control}} of {{Matter}}},
  author = {Ashida, Yuto and {\.I}mamo{\u g}lu, Ata{\c c} and Faist, J{\'e}r{\^o}me and Jaksch, Dieter and Cavalleri, Andrea and Demler, Eugene},
  year = 2020,
  month = nov,
  journal = {Physical Review X},
  volume = {10},
  number = {4},
  pages = {041027},
  publisher = {American Physical Society},
  doi = {10.1103/PhysRevX.10.041027},
  urldate = {2026-11-04},
}

@article{balut2025a,
  title = {Quantum Entanglement and Quantum Geometry Measured with Inelastic X-Ray Scattering},
  author = {Ba{\l}ut, David and Bradlyn, Barry and Abbamonte, Peter},
  year = 2025,
  month = mar,
  journal = {Physical Review B},
  volume = {111},
  number = {12},
  pages = {125161},
  publisher = {American Physical Society},
  doi = {10.1103/PhysRevB.111.125161},
  urldate = {2025-04-09},
}

@misc{batra_bound_2024,
  title = {A {{Bound}} on {{Topological Gap}} from {{Newton}}'s {{Laws}}},
  author = {Batra, Navketan and Feldman, D. E.},
  year = 2024,
  month = jul,
  publisher = {arXiv},
}

@article{chirolliDrudeWeightCyclotron2012,
  title = {Drude {{Weight}}, {{Cyclotron Resonance}}, and the {{Dicke Model}} of {{Graphene Cavity QED}}},
  author = {Chirolli, Luca and Polini, Marco and Giovannetti, Vittorio and MacDonald, Allan H.},
  year = 2012,
  month = dec,
  journal = {Physical Review Letters},
  volume = {109},
  number = {26},
  pages = {267404},
  issn = {0031-9007, 1079-7114},
  doi = {10.1103/PhysRevLett.109.267404},
  urldate = {2026-11-03},
  langid = {english},
}

@article{claassen2015,
  title = {Position-{{Momentum Duality}} and {{Fractional Quantum Hall Effect}} in {{Chern Insulators}}},
  author = {Claassen, Martin and Lee, Ching Hua and Thomale, Ronny and Qi, Xiao-Liang and Devereaux, Thomas P.},
  year = 2015,
  month = jun,
  journal = {Physical Review Letters},
  volume = {114},
  number = {23},
  pages = {236802},
  publisher = {American Physical Society},
  doi = {10.1103/PhysRevLett.114.236802},
  urldate = {2023-05-29},
}

@misc{dag2026,
  title = {Quantum {{Hall Ferromagnetism}} in a {{Cavity Vacuum}}},
  author = {Dag, Ceren B. and Brey, Luis and Murthy, Ganpathy and Fertig, H. A.},
  year = 2026,
  month = sep,
  number = {arXiv:2609.14838},
  eprint = {2609.14838},
  primaryclass = {cond-mat.str-el},
  publisher = {arXiv},
  doi = {10.48550/arXiv.2609.14838},
  urldate = {2026-09-16},
  archiveprefix = {arXiv},
}

@article{dong2023,
  title = {Composite {{Fermi Liquid}} at {{Zero Magnetic Field}} in {{Twisted MoTe}} 2},
  author = {Dong, Junkai and Wang, Jie and Ledwith, Patrick J. and Vishwanath, Ashvin and Parker, Daniel E.},
  year = 2023,
  month = sep,
  journal = {Physical Review Letters},
  volume = {131},
  number = {13},
  pages = {136502},
  issn = {0031-9007, 1079-7114},
  doi = {10.1103/PhysRevLett.131.136502},
  urldate = {2024-11-06},
}

@article{eckhardt2022,
  title = {Quantum {{Floquet}} Engineering with an Exactly Solvable Tight-Binding Chain in a Cavity},
  author = {Eckhardt, Christian J. and Passetti, Giacomo and Othman, Moustafa and Karrasch, Christoph and Cavaliere, Fabio and Sentef, Michael A. and Kennes, Dante M.},
  year = 2022,
  month = may,
  journal = {Communications Physics},
  volume = {5},
  number = {1},
  pages = {122},
  publisher = {Nature Publishing Group},
  issn = {2399-3650},
  doi = {10.1038/s42005-022-00880-9},
  urldate = {2026-10-01},
  langid = {english},
}

@article{enkner2025,
  title = {Tunable Vacuum-Field Control of Fractional and Integer Quantum {{Hall}} Phases},
  author = {Enkner, Josefine and Graziotto, Lorenzo and Bori{\c c}i, Dalin and Appugliese, Felice and Reichl, Christian and Scalari, Giacomo and Regnault, Nicolas and Wegscheider, Werner and Ciuti, Cristiano and Faist, J{\'e}r{\^o}me},
  year = 2025,
  month = may,
  journal = {Nature},
  volume = {641},
  number = {8064},
  pages = {884--889},
  publisher = {Nature Publishing Group},
  issn = {1476-4687},
  doi = {10.1038/s41586-025-08894-3},
  urldate = {2025-12-03},
  langid = {english},
}

@article{forn-diaz2019,
  title = {Ultrastrong Coupling Regimes of Light-Matter Interaction},
  author = {{Forn-D{\'i}az}, P. and Lamata, L. and Rico, E. and Kono, J. and Solano, E.},
  year = 2019,
  month = jun,
  journal = {Reviews of Modern Physics},
  volume = {91},
  number = {2},
  pages = {025005},
  publisher = {American Physical Society},
  doi = {10.1103/RevModPhys.91.025005},
  urldate = {2025-11-05},
}

@misc{guoMathematicalStudyPeriodic2026,
  title = {A Mathematical Study of Periodic Band Inversion},
  author = {Guo, Tyler and Zworski, Maciej},
  year = 2026,
  month = jul,
  number = {arXiv:2605.08481},
  eprint = {2605.08481},
  primaryclass = {math-ph},
  publisher = {arXiv},
  doi = {10.48550/arXiv.2605.08481},
  urldate = {2026-11-20},
  archiveprefix = {arXiv},
}

@misc{guoSemiclassicalBandSplitting2026,
  title = {Semiclassical {{Band Splitting}} in the {{Infinite Chern Band Model}}},
  author = {Guo, Tyler},
  year = 2026,
  month = oct,
  number = {arXiv:2610.21462},
  eprint = {2610.21462},
  primaryclass = {math-ph},
  publisher = {arXiv},
  doi = {10.48550/arXiv.2610.21462},
  urldate = {2026-11-20},
  archiveprefix = {arXiv},
}

@article{haldane1988,
  title = {Model for a {{Quantum Hall Effect}} without {{Landau Levels}}: {{Condensed-Matter Realization}} of the "{{Parity Anomaly}}"},
  shorttitle = {Model for a {{Quantum Hall Effect}} without {{Landau Levels}}},
  author = {Haldane, F. D. M.},
  year = 1988,
  month = oct,
  journal = {Physical Review Letters},
  volume = {61},
  number = {18},
  pages = {2015--2018},
  publisher = {American Physical Society},
  doi = {10.1103/PhysRevLett.61.2015},
  urldate = {2023-07-28},
}

@article{hubener2021,
  title = {Engineering Quantum Materials with Chiral Optical Cavities},
  author = {H{\"u}bener, Hannes and De Giovannini, Umberto and Sch{\"a}fer, Christian and Andberger, Johan and Ruggenthaler, Michael and Faist, Jerome and Rubio, Angel},
  year = 2021,
  month = apr,
  journal = {Nature Materials},
  volume = {20},
  number = {4},
  pages = {438--442},
  publisher = {Nature Publishing Group},
  issn = {1476-4660},
  doi = {10.1038/s41563-020-00801-7},
  urldate = {2026-02-13},
  langid = {english},
}

@article{jarcCavitymediatedThermalControl2023,
  title = {Cavity-Mediated Thermal Control of Metal-to-Insulator Transition in {{1T-TaS2}}},
  author = {Jarc, Giacomo and Mathengattil, Shahla Yasmin and Montanaro, Angela and Giusti, Francesca and Rigoni, Enrico Maria and Sergo, Rudi and Fassioli, Francesca and Winnerl, Stephan and Dal Zilio, Simone and Mihailovic, Dragan and Prelov{\v s}ek, Peter and Eckstein, Martin and Fausti, Daniele},
  year = 2023,
  month = oct,
  journal = {Nature},
  volume = {622},
  number = {7983},
  pages = {487--492},
  publisher = {Nature Publishing Group},
  issn = {1476-4687},
  doi = {10.1038/s41586-023-06596-2},
  urldate = {2026-11-24},
  langid = {english},
}

@article{kerenCavityalteredSuperconductivity2026,
  title = {Cavity-Altered Superconductivity},
  author = {Keren, Itai and Webb, Tatiana A. and Zhang, Shuai and Xu, Jikai and Sun, Dihao and Kim, Brian S. Y. and Shin, Dongbin and Zhang, Songtian S. and Zhang, Junhe and Pereira, Giancarlo and Yao, Juntao and Okugawa, Takuya and Michael, Marios H. and Vi{\~n}as Bostr{\"o}m, Emil and Edgar, James H. and Wolf, Stuart and Julian, Matthew and Prasankumar, Rohit P. and Miyagawa, Kazuya and Kanoda, Kazushi and Gu, Genda and Cothrine, Matthew and Mandrus, David and Buzzi, Michele and Cavalleri, Andrea and Dean, Cory R. and Kennes, Dante M. and Millis, Andrew J. and Li, Qiang and Sentef, Michael A. and Rubio, Angel and Pasupathy, Abhay N. and Basov, D. N.},
  year = 2026,
  month = feb,
  journal = {Nature},
  volume = {650},
  number = {8103},
  pages = {864--868},
  publisher = {Nature Publishing Group},
  issn = {1476-4687},
  doi = {10.1038/s41586-025-10062-6},
  urldate = {2026-11-02},
  langid = {english},
}

@article{Kubo1957,
  title = {Statistical-{{Mechanical Theory}} of {{Irreversible Processes}}. {{II}}. {{Response}} to {{Thermal Disturbance}}},
  author = {Kubo, Ryogo and Yokota, Mario and Nakajima, Sadao},
  year = 1957,
  month = nov,
  journal = {Journal of the Physical Society of Japan},
  volume = {12},
  number = {11},
  pages = {1203--1211},
  issn = {0031-9015},
  doi = {10.1143/JPSJ.12.1203},
  urldate = {2020-06-14},
}

@misc{kulkarniChiralVacuumEngineering2026,
  title = {Chiral {{Vacuum Engineering}} of {{Quantum Hall Matter}}},
  author = {Kulkarni, Kiran M. and Baydin, Andrey and Bamba, Motoaki and Kono, Junichiro and Dag, Ceren B. and Rokaj, Vasil},
  year = 2026,
  month = oct,
  number = {arXiv:2610.02400},
  eprint = {2610.02400},
  primaryclass = {cond-mat.mes-hall},
  publisher = {arXiv},
  doi = {10.48550/arXiv.2610.02400},
  urldate = {2026-11-02},
  archiveprefix = {arXiv},
}

@article{latiniFerroelectricPhotoGround2021,
  title = {The Ferroelectric Photo Ground State of {{SrTiO3}}: {{Cavity}} Materials Engineering},
  shorttitle = {The Ferroelectric Photo Ground State of {{SrTiO3}}},
  author = {Latini, Simone and Shin, Dongbin and Sato, Shunsuke A. and Sch{\"a}fer, Christian and De Giovannini, Umberto and H{\"u}bener, Hannes and Rubio, Angel},
  year = 2021,
  month = aug,
  journal = {Proceedings of the National Academy of Sciences},
  volume = {118},
  number = {31},
  pages = {e2105618118},
  publisher = {Proceedings of the National Academy of Sciences},
  doi = {10.1073/pnas.2105618118},
  urldate = {2026-11-04},
  langid = {english},
}

@article{ledwith2022,
  title = {Family of {{Ideal Chern Flatbands}} with {{Arbitrary Chern Number}} in {{Chiral Twisted Graphene Multilayers}}},
  author = {Ledwith, Patrick J. and Vishwanath, Ashvin and Khalaf, Eslam},
  year = 2022,
  month = apr,
  journal = {Physical Review Letters},
  volume = {128},
  number = {17},
  pages = {176404},
  issn = {0031-9007, 1079-7114},
  doi = {10.1103/PhysRevLett.128.176404},
  urldate = {2024-11-20},
}

@article{marzari1997,
  title = {Maximally Localized Generalized {{Wannier}} Functions for Composite Energy Bands},
  author = {Marzari, Nicola and Vanderbilt, David},
  year = 1997,
  month = nov,
  journal = {Physical Review B},
  volume = {56},
  number = {20},
  pages = {12847--12865},
  issn = {0163-1829, 1095-3795},
  doi = {10.1103/PhysRevB.56.12847},
  urldate = {2023-07-28},
}

@article{masuki2023,
  title = {Berry Phase and Topology in Ultrastrongly Coupled Quantum Light-Matter Systems},
  author = {Masuki, Kanta and Ashida, Yuto},
  year = 2023,
  month = may,
  journal = {Physical Review B},
  volume = {107},
  number = {19},
  pages = {195104},
  issn = {2469-9950, 2469-9969},
  doi = {10.1103/PhysRevB.107.195104},
  urldate = {2026-02-13},
  langid = {english},
}

@misc{mehioCavityengineeredFerroelectricitySrTiO$_3$2026,
  title = {Cavity-Engineered Ferroelectricity in {{SrTiO}}\$\_3\$},
  author = {Mehio, Omar and Griffitt, Sylvia and Pierce, Andrew and Bostrom, Emil V. and Kim, Hanbyul and Sotir, Dylan P. and Schlom, Darrell G. and Latini, Simone and Mak, Kin Fai and Shan, Jie and Shin, Dongbin and Rubio, Angel and Disa, Ankit S.},
  year = 2026,
  month = oct,
  number = {arXiv:2610.40756},
  eprint = {2610.40756},
  primaryclass = {cond-mat.mtrl-sci},
  publisher = {arXiv},
  doi = {10.48550/arXiv.2610.40756},
  urldate = {2026-11-04},
  archiveprefix = {arXiv},
}

@article{niu1985,
  title = {Quantized {{Hall}} Conductance as a Topological Invariant},
  author = {Niu, Qian and Thouless, D. J. and Wu, Yong-Shi},
  year = 1985,
  month = mar,
  journal = {Physical Review B},
  volume = {31},
  number = {6},
  pages = {3372--3377},
  issn = {0163-1829},
  doi = {10.1103/PhysRevB.31.3372},
  urldate = {2023-05-28},
}

@article{onishi2024e,
  title = {Fundamental {{Bound}} on {{Topological Gap}}},
  author = {Onishi, Yugo and Fu, Liang},
  year = 2024,
  month = mar,
  journal = {Physical Review X},
  volume = {14},
  number = {1},
  pages = {011052},
  publisher = {American Physical Society},
  doi = {10.1103/PhysRevX.14.011052},
  urldate = {2024-04-03},
}

@article{onishi2025b,
  title = {Quantum Weight: {{A}} Fundamental Property of Quantum Many-Body Systems},
  shorttitle = {Quantum Weight},
  author = {Onishi, Yugo and Fu, Liang},
  year = 2025,
  month = may,
  journal = {Physical Review Research},
  volume = {7},
  number = {2},
  pages = {023158},
  publisher = {American Physical Society},
  doi = {10.1103/PhysRevResearch.7.023158},
  urldate = {2025-06-23},
}

@article{paravicini-baglianiMagnetotransportControlledLandau2019,
  title = {Magneto-Transport Controlled by {{Landau}} Polariton States},
  author = {{Paravicini-Bagliani}, Gian L. and Appugliese, Felice and Richter, Eli and Valmorra, Federico and Keller, Janine and Beck, Mattias and Bartolo, Nicola and R{\"o}ssler, Clemens and Ihn, Thomas and Ensslin, Klaus and Ciuti, Cristiano and Scalari, Giacomo and Faist, J{\'e}r{\^o}me},
  year = 2019,
  month = feb,
  journal = {Nature Physics},
  volume = {15},
  number = {2},
  pages = {186--190},
  publisher = {Nature Publishing Group},
  issn = {1745-2481},
  doi = {10.1038/s41567-018-0346-y},
  urldate = {2026-11-24},
  langid = {english},
}

@article{peotta2015,
  title = {Superfluidity in Topologically Nontrivial Flat Bands},
  author = {Peotta, Sebastiano and T{\"o}rm{\"a}, P{\"a}ivi},
  year = 2015,
  month = nov,
  journal = {Nature Communications},
  volume = {6},
  number = {1},
  pages = {8944},
  publisher = {Nature Publishing Group},
  issn = {2041-1723},
  doi = {10.1038/ncomms9944},
  urldate = {2023-05-12},
}

@article{rioloTuningFermiLiquids2025,
  title = {Tuning {{Fermi}} Liquids with Polaritonic Cavities},
  author = {Riolo, Riccardo and Tomadin, Andrea and Mazza, Giacomo and Asgari, Reza and MacDonald, Allan H. and Polini, Marco},
  year = 2025,
  month = aug,
  journal = {Proceedings of the National Academy of Sciences},
  volume = {122},
  number = {32},
  pages = {e2407995122},
  issn = {0027-8424, 1091-6490},
  doi = {10.1073/pnas.2407995122},
  urldate = {2026-11-10},
  langid = {english},
}

@article{rokajFreeElectronGas2022,
  title = {Free Electron Gas in Cavity Quantum Electrodynamics},
  author = {Rokaj, Vasil and Ruggenthaler, Michael and Eich, Florian G. and Rubio, Angel},
  year = 2022,
  month = jan,
  journal = {Physical Review Research},
  volume = {4},
  number = {1},
  pages = {013012},
  publisher = {American Physical Society},
  doi = {10.1103/PhysRevResearch.4.013012},
  urldate = {2026-11-05},
}

@article{rokajWeakenedTopologicalProtection2023,
  title = {Weakened {{Topological Protection}} of the {{Quantum Hall Effect}} in a {{Cavity}}},
  author = {Rokaj, Vasil and Wang, Jie and Sous, John and Penz, Markus and Ruggenthaler, Michael and Rubio, Angel},
  year = 2023,
  month = nov,
  journal = {Physical Review Letters},
  volume = {131},
  number = {19},
  eprint = {2305.10558},
  primaryclass = {cond-mat.mes-hall},
  pages = {196602},
  issn = {0031-9007, 1079-7114},
  doi = {10.1103/PhysRevLett.131.196602},
  urldate = {2026-10-30},
  archiveprefix = {arXiv},
  langid = {english},
}

@article{roman-rocheLinearResponseTheory2025,
  title = {Linear Response Theory for Cavity {{QED}} Materials at Arbitrary Light-Matter Coupling Strengths},
  author = {{Rom{\'a}n-Roche}, Juan and {G{\'o}mez-Le{\'o}n}, {\'A}lvaro and Luis, Fernando and Zueco, David},
  year = 2025,
  month = jan,
  journal = {Physical Review B},
  volume = {111},
  number = {3},
  pages = {035156},
  publisher = {American Physical Society},
  doi = {10.1103/PhysRevB.111.035156},
  urldate = {2026-11-10},
}

@article{roy2014,
  title = {Band Geometry of Fractional Topological Insulators},
  author = {Roy, Rahul},
  year = 2014,
  month = oct,
  journal = {Physical Review B},
  volume = {90},
  number = {16},
  pages = {165139},
  publisher = {American Physical Society},
  doi = {10.1103/PhysRevB.90.165139},
  urldate = {2023-05-12},
}

@article{scalariUltrastrongCouplingCyclotron2012,
  title = {Ultrastrong {{Coupling}} of the {{Cyclotron Transition}} of a {{2D Electron Gas}} to a {{THz Metamaterial}}},
  author = {Scalari, G. and Maissen, C. and Tur{\v c}inkov{\'a}, D. and Hagenm{\"u}ller, D. and De Liberato, S. and Ciuti, C. and Reichl, C. and Schuh, D. and Wegscheider, W. and Beck, M. and Faist, J.},
  year = 2012,
  month = mar,
  journal = {Science},
  volume = {335},
  number = {6074},
  pages = {1323--1326},
  publisher = {American Association for the Advancement of Science},
  doi = {10.1126/science.1216022},
  urldate = {2026-11-03},
}

@article{schlawinCavityMediatedElectronPhotonSuperconductivity2019,
  title = {Cavity-{{Mediated Electron-Photon Superconductivity}}},
  author = {Schlawin, Frank and Cavalleri, Andrea and Jaksch, Dieter},
  year = 2019,
  month = apr,
  journal = {Physical Review Letters},
  volume = {122},
  number = {13},
  pages = {133602},
  issn = {0031-9007, 1079-7114},
  doi = {10.1103/PhysRevLett.122.133602},
  urldate = {2026-11-13},
  langid = {english},
}

@article{sentefCavityQuantumelectrodynamicalPolaritonically2018,
  title = {Cavity Quantum-Electrodynamical Polaritonically Enhanced Electron-Phonon Coupling and Its Influence on Superconductivity},
  author = {Sentef, M. A. and Ruggenthaler, M. and Rubio, A.},
  year = 2018,
  month = nov,
  journal = {Science Advances},
  volume = {4},
  number = {11},
  pages = {eaau6969},
  publisher = {American Association for the Advancement of Science},
  doi = {10.1126/sciadv.aau6969},
  urldate = {2026-11-24},
}

@article{smolkaCavityQuantumElectrodynamics2014,
  title = {Cavity Quantum Electrodynamics with Many-Body States of a Two-Dimensional Electron Gas},
  author = {Smolka, Stephan and Wuester, Wolf and Haupt, Florian and Faelt, Stefan and Wegscheider, Werner and Imamoglu, Ata{\c c}},
  year = 2014,
  month = oct,
  journal = {Science},
  volume = {346},
  number = {6207},
  pages = {332--335},
  publisher = {American Association for the Advancement of Science},
  doi = {10.1126/science.1258595},
  urldate = {2026-11-03},
}

@article{souza2000,
  title = {Polarization and Localization in Insulators: {{Generating}} Function Approach},
  shorttitle = {Polarization and Localization in Insulators},
  author = {Souza, Ivo and Wilkens, Tim and Martin, Richard M.},
  year = 2000,
  month = jul,
  journal = {Physical Review B},
  volume = {62},
  number = {3},
  pages = {1666--1683},
  publisher = {American Physical Society},
  doi = {10.1103/PhysRevB.62.1666},
  urldate = {2023-04-18},
}

@article{tam2024c,
  title = {Corner {{Charge Fluctuation}} as an {{Observable}} for {{Quantum Geometry}} and {{Entanglement}} in {{Two}}-Dimensional {{Insulators}}},
  author = {Tam, Pok Man and {Herzog-Arbeitman}, Jonah and Yu, Jiabin},
  year = 2024,
  month = dec,
  journal = {Physical Review Letters},
  volume = {133},
  number = {24},
  eprint = {2406.17023},
  primaryclass = {cond-mat},
  pages = {246603},
  issn = {0031-9007, 1079-7114},
  doi = {10.1103/PhysRevLett.133.246603},
  urldate = {2025-01-17},
  archiveprefix = {arXiv},
}

@article{tan2024,
  title = {Parent {{Berry Curvature}} and the {{Ideal Anomalous Hall Crystal}}},
  author = {Tan, Tixuan and Devakul, Trithep},
  year = 2024,
  month = nov,
  journal = {Physical Review X},
  volume = {14},
  number = {4},
  pages = {041040},
  issn = {2160-3308},
  doi = {10.1103/PhysRevX.14.041040},
  urldate = {2026-02-13},
  langid = {english},
}

@article{thomasExploringSuperconductivityStrong2025,
  title = {Exploring {{Superconductivity}} under {{Strong Coupling}} with the {{Vacuum Electromagnetic Field}}},
  author = {Thomas, Anoop and Devaux, Elo{\"i}se and Nagarajan, Kalaivanan and Chervy, Thibault and Seidel, Marcus and Hagenm{\"u}ller, David and Sch{\"u}tz, Stefan and Schachenmayer, Johannes and Genet, Cyriaque and Pupillo, Guido and Ebbesen, Thomas W.},
  year = 2025,
  month = apr,
  journal = {The Journal of Chemical Physics},
  volume = {162},
  number = {13},
  eprint = {1911.01459},
  primaryclass = {cond-mat.supr-con},
  pages = {134701},
  issn = {0021-9606, 1089-7690},
  doi = {10.1063/5.0231202},
  urldate = {2026-11-13},
  archiveprefix = {arXiv},
}

@article{thomasLargeEnhancementFerromagnetism2021,
  title = {Large {{Enhancement}} of {{Ferromagnetism}} under a {{Collective Strong Coupling}} of {{YBCO Nanoparticles}}},
  author = {Thomas, Anoop and Devaux, Eloise and Nagarajan, Kalaivanan and Rogez, Guillaume and Seidel, Marcus and Richard, Fanny and Genet, Cyriaque and Drillon, Marc and Ebbesen, Thomas W.},
  year = 2021,
  month = may,
  journal = {Nano Letters},
  volume = {21},
  number = {10},
  pages = {4365--4370},
  issn = {1530-6984, 1530-6992},
  doi = {10.1021/acs.nanolett.1c00973},
  urldate = {2026-11-13},
  langid = {english},
}

@article{tokatly2021,
  title = {Vacuum Anomalous {{Hall}} Effect in Gyrotropic Cavity},
  author = {Tokatly, I. V. and Gulevich, D. R. and Iorsh, I.},
  year = 2021,
  month = aug,
  journal = {Physical Review B},
  volume = {104},
  number = {8},
  pages = {L081408},
  issn = {2469-9950, 2469-9969},
  doi = {10.1103/PhysRevB.104.L081408},
  urldate = {2026-01-29},
  langid = {english},
}

@article{wang2021a,
  title = {Exact {{Landau Level Description}} of {{Geometry}} and {{Interaction}} in a {{Flatband}}},
  author = {Wang, Jie and Cano, Jennifer and Millis, Andrew J. and Liu, Zhao and Yang, Bo},
  year = 2021,
  month = dec,
  journal = {Physical Review Letters},
  volume = {127},
  number = {24},
  eprint = {2105.07491},
  primaryclass = {cond-mat},
  pages = {246403},
  issn = {0031-9007, 1079-7114},
  doi = {10.1103/PhysRevLett.127.246403},
  urldate = {2023-04-13},
  archiveprefix = {arXiv},
}

@article{Xiao2010,
  title = {Berry Phase Effects on Electronic Properties},
  author = {Xiao, Di and Chang, Ming-Che and Niu, Qian},
  year = 2010,
  month = jul,
  journal = {Reviews of Modern Physics},
  volume = {82},
  number = {3},
  pages = {1959--2007},
  issn = {0034-6861},
  doi = {10.1103/RevModPhys.82.1959},
  urldate = {2020-02-17},
}
